\documentclass[aps,prl,twocolumn,superscriptaddress,longbibliography]{revtex4-2}
\usepackage{amssymb} 
\usepackage{graphicx,color} 
\usepackage{bbm} 
\usepackage{multirow}
\usepackage{amsmath}
\usepackage{mathrsfs} 
\usepackage{hyperref}
\usepackage[T1]{fontenc}
\usepackage[usenames,dvipsnames]{xcolor}
\usepackage{color}
\usepackage{float}
\definecolor{darkgreen}{rgb}{0,0.6,0}
\definecolor{darkblue}{rgb}{0,0,0.6}
\definecolor{darkred}{rgb}{0.6,0,0}
\definecolor{darkpurple}{rgb}{0.5,0,0.5}

\hypersetup{
bookmarksopen=true,
pdftitle="",
pdfauthor="", 
pdftoolbar=false, 
pdfstartview={FitH},		
pdfmenubar=true,			
pdfhighlight=/O,			
colorlinks=true,			
urlcolor=darkblue,
citecolor=darkblue,		
linkcolor=darkblue}

\usepackage{tikz}
\usepackage{amsmath}
\usepackage{amsfonts}
\usepackage{cases}
\usepackage{xspace}
\usepackage{psfrag}
\usepackage{color}
\usepackage{xcolor}

\usepackage{dsfont}

\newcommand{\canetset}[1]{{\mathchoice {\hbox{$\sf\textstyle #1\kern-0.4em #1$}}
{\hbox{$\sf\textstyle #1\kern-0.4em #1$}}
{\hbox{$\sf\scriptstyle #1\kern-0.3em #1$}}
{\hbox{$\sf\scriptscriptstyle #1\kern-0.2em #1$}}}}

\def\nbZ{{\mathchoice {\hbox{$\sf\textstyle Z\kern-0.4em Z$}}
{\hbox{$\sf\textstyle Z\kern-0.4em Z$}}
{\hbox{$\sf\scriptstyle Z\kern-0.3em Z$}}
{\hbox{$\sf\scriptscriptstyle Z\kern-0.2em Z$}}}}

\newlength \standardfigwidth
\DeclareMathAlphabet{\matheub}{U}{eur}{m}{n}

\newcounter{exercise}
{\addtocounter{exercise}{1}\begin{center}\begin{minipage}{0.8\linewidth}\textbf{Exercise
\arabic{exercise}:}\begin{itshape}}
{\end{itshape}\end{minipage}\end{center}}

\makeatletter
\newcommand{\creat}[3][]{\@ifempty{#1}{#2^{\dagger}}{\left(#2^{\dagger}\right)^{#1}}\@ifempty{#3}{}{\!(#3)}}

\newcommand{\creatDoi}[3][]{\@ifempty{#1}{\tilde{#2}}{\left(\tilde{#2}\right)^{#1}}\@ifempty{#3}{}{(#3)}}

\newcommand{\annih}[3][]{#2\@ifempty{#1}{}{^{#1}}\@ifempty{#3}{}{(#3)}}

\makeatother

% ...

\newlength{\bibmarkkeyAleft}

\newlength{\bibmarkkeyBleft}

\newlength{\bibmarkkeyCleft}

\newlength{\bibmarkkeyDleft}

\tikzset{
xxtsubstrate/.style={decorate, 
line width=1pt,
draw=olive, 
decoration=snake, 
segment amplitude=0.75mm, 
line after snake=0.25mm,
line before snake=0.25mm
},
tsubstrate/.style={decorate, 
line width=1pt,
draw=olive, 
decoration=snake, 
segment amplitude=0.5mm, 
segment length=5pt,
segment amplitude=0.2mm, 
line after snake=1mm,
line before snake=1mm
},
Bsubstrate/.style={decorate, 
line width=1pt,
draw=olive, 
decoration=snake,
segment length=5pt,
segment aspect=0,
segment amplitude=0.5mm, 
line after snake=0mm,
line before snake=0mm
},
substrate/.style={decorate, 
line width=1pt,
draw=olive, 
snake=snake, 
decoration=snake, 
segment length=5pt,
segment amplitude=0.5mm, 
line after snake=0.5mm,
line before snake=0.5mm
},
activity/.style={very thick,draw=red,postaction={decorate},
decoration={markings,mark=at position .5 with
{\arrow[draw=red]{>}}}},
cactivity/.style={very thick,draw=yellow,postaction={decorate},
decoration={markings,mark=at position .5 with
{\arrow[draw=yellow]{<}}}},
tactivity/.style={thick,draw=red,postaction={decorate},
decoration={markings,mark=at position .5 with
{\arrow[draw=red]{>}}}},
tEPSactivity/.style={thick,draw=red,postaction={decorate},
decoration={markings,mark=at position .55 with
{\arrow[draw=red]{>}}}},
tAactivity/.style={thick,draw=red},
Aactivity/.style={very thick,draw=black},
Bactivity/.style={very thick,draw=black,dashed},
dotactivity/.style={very thick,draw=black,dotted},
Cactivity/.style={very thick,draw=black,decorate,decoration=snake},
Baractivity/.style={very thick,draw=black},
tSactivity/.style={thick,draw=red,postaction={decorate},
decoration={markings,mark=at position .7 with
{\arrow[draw=red]{>}}}},
Sactivity/.style={very thick,draw=red,postaction={decorate},
decoration={markings,mark=at position .7 with
{\arrow[draw=red]{>}}}}
}
\tikzset{
  terminal/.style = {
    rectangle,
    align = center,
    minimum size = 6mm,
    rounded corners = 3mm,
    very thick,
    draw = black!50,
    top color = white,
    bottom color = black!20,
  }
}

\tikzset{
    position label/.style={
       below = 3pt,
       text height = 1.5ex,
       text depth = 1ex
    },
   brace/.style={
     decoration={brace, mirror},
     decorate
   }
}

\usetikzlibrary{decorations.pathmorphing}
\usetikzlibrary{decorations.markings}

  \usetikzlibrary{snakes}

\usepackage{CJK}

\newcommand{\jtlname}{\begin{CJK*}{UTF8}{gbsn}李骏腾\end{CJK*}}

\allowdisplaybreaks

\CJKnospace
\begin{document}

\title{Multifaceted Effects of Active Turbulence on the Clustering of Attractive Particles}

\author{Junteng Li (\jtlname)}
\affiliation{Fujian Provincial Key Laboratory for Soft Functional Materials Research,
Research Institute for Biomimetics and Soft Matter, Department of
Physics, Xiamen University, Xiamen, Fujian 361005, China}

\author{Zhihong You}
\email{zhyou@xmu.edu.cn}
\affiliation{Fujian Provincial Key Laboratory for Soft Functional Materials Research,
Research Institute for Biomimetics and Soft Matter, Department of
Physics, Xiamen University, Xiamen, Fujian 361005, China}
\date{\today}

\begin{abstract}
Active turbulence is often treated as a source of enhanced diffusion or an effective thermal bath. Here, we reveal its multifaceted effects on the aggregation of passive attractive particles using Morse particles advected by a Toner--Tu--Swift--Hohenberg turbulent flow. We identify three dynamical states---an arrested gel state, a macroscopic-cluster state, and a dynamic finite-cluster state---organized by a tearing number characterizing the competition between particle cohesion and flow-induced tearing. The evolution toward these states is governed by the spatiotemporal structure of the flow, from early cluster fusion facilitated by finite flow memory to late-stage coarsening governed by size-dependent cluster transport. Independent measurements of size-dependent cluster diffusivity quantitatively account for the smaller coarsening exponents under active turbulence than under thermal noise, precluding a single effective-temperature description. When tearing arrests macroscopic coarsening, the balance between flow-induced strain and cohesion selects a characteristic cluster size inversely proportional to the strain rate, rescaling by which approximately collapses the steady-state distributions above this scale. These findings establish active turbulence as a structured nonequilibrium drive that controls both the kinetics of aggregation and the selection of emergent structures.
\end{abstract}

\maketitle


How active environments control the collective organization of passive matter is a fundamental question in nonequilibrium statistical physics~\cite{Ramaswamy2010,Marchetti2013,Bechinger2016}. In equilibrium, the influence of a surrounding bath can often be summarized by a temperature and a mobility, which connect microscopic fluctuations to diffusion, relaxation, and phase ordering~\cite{Einstein1905,Kubo1966,Bray1994}. Active environments are qualitatively different: continuous energy injection generates fluctuations with finite persistence, spatial correlations, and coherent flow structures~\cite{Dombrowski2004,Sokolov2007,Wensink2012,Sanchez2012,Alert2022}. Consequently, an active bath can do more than enhance random motion. It can transport passive constituents coherently, promote their encounters, deform the structures they form, and compete with the interactions that bind them together~\cite{Kaiser2014,SinghChaudhuri2024}. These effects become particularly consequential for attractive particles, whose collective evolution involves successive processes of local aggregation, cluster transport and fusion, macroscopic coarsening, and possible fragmentation. The generic challenge is therefore to understand how the structure of a nonequilibrium environment is transduced into the kinetic pathways, growth laws, and steady-state structures of interacting passive matter.

Early studies of passive tracers in suspensions of swimming microorganisms revealed distinctive transport properties of active baths, including non-Brownian displacement statistics, short-time superdiffusion, and enhanced long-time diffusion~\cite{WuLibchaber2000,KimBreuer2004,Leptos2009,Kurtuldu2011,Mino2011,Valeriani2011,Jepson2013}. Subsequent studies of interacting passive particles showed that active baths can also mediate effective interactions, thereby modifying collective organization beyond their effects on single-particle transport~\cite{Angelani2011,Ray2014,Harder2014,Ni2015,Stenhammar2015,Gokhale2022}. In phase-separating fluids, external stirring has been shown to arrest coarsening through repeated domain breakup and recoalescence~\cite{Lacasta1995,Hashimoto1995,Berti2005,Stansell2006,Perlekar2014,Perlekar2017}, while active stresses can suppress macroscopic phase separation and sustain dynamic states in which droplets continually merge and split~\cite{Tiribocchi2015,SinghCates2019,CatesNardini2025}. More recently, studies of condensates in self-stirring active fluids have linked coarsening kinetics to size-dependent motility and collision statistics~\cite{Laprade2026}, highlighting the importance of transport properties in collective growth. Despite these advances, it remains unclear how the intrinsic spatiotemporal structure of active turbulence shapes the aggregation of passive particles bound by direct attraction. In particular, how do finite flow memory, spatially correlated transport, and flow-induced deformation govern different stages of aggregation, determine the coarsening law, and select the eventual cluster size? To what extent can these effects be captured by an effective-temperature description?

To address these questions, we study passive particles interacting through a short-range Morse potential and advected by a statistically stationary Toner--Tu--Swift--Hohenberg turbulent flow~\cite{Morse1929,Wensink2012,Dunkel2013PRL,Dunkel2013NJP}. We show that active turbulence governs particle aggregation through distinct but interconnected mechanisms. Depending on the competition between flow-induced tearing and particle cohesion, characterized by a tearing number, the flow can preserve an arrested network, facilitate macroscopic coarsening, or sustain a dynamic population of finite clusters. Despite these distinct long-time structures, early aggregation follows a common multistage pathway, arising from the interplay between local attraction, coherent cluster transport, and the eventual loss of flow memory. During subsequent coarsening, spatial averaging over vortical structures increasingly suppresses cluster mobility as clusters grow. In the fusion-dominated regime, independent measurements of this size-dependent diffusivity quantitatively explain the different coarsening exponents under active and thermal driving, revealing why normal cluster diffusion does not imply thermal-like coarsening. As tearing becomes sufficiently strong to disrupt compact clusters, the transport-controlled coarsening picture breaks down. A mechanical balance between flow-induced strain and particle cohesion then selects a characteristic cluster size, rescaling by which approximately collapses the steady-state distributions above this scale. Together, these results establish a physical connection between the spatiotemporal structure of active turbulence and the kinetic pathways, growth laws, and structural scales of attractive particle systems.

\section{Model}

\begin{figure*}[t]
    \centering
    \includegraphics[width=\textwidth]{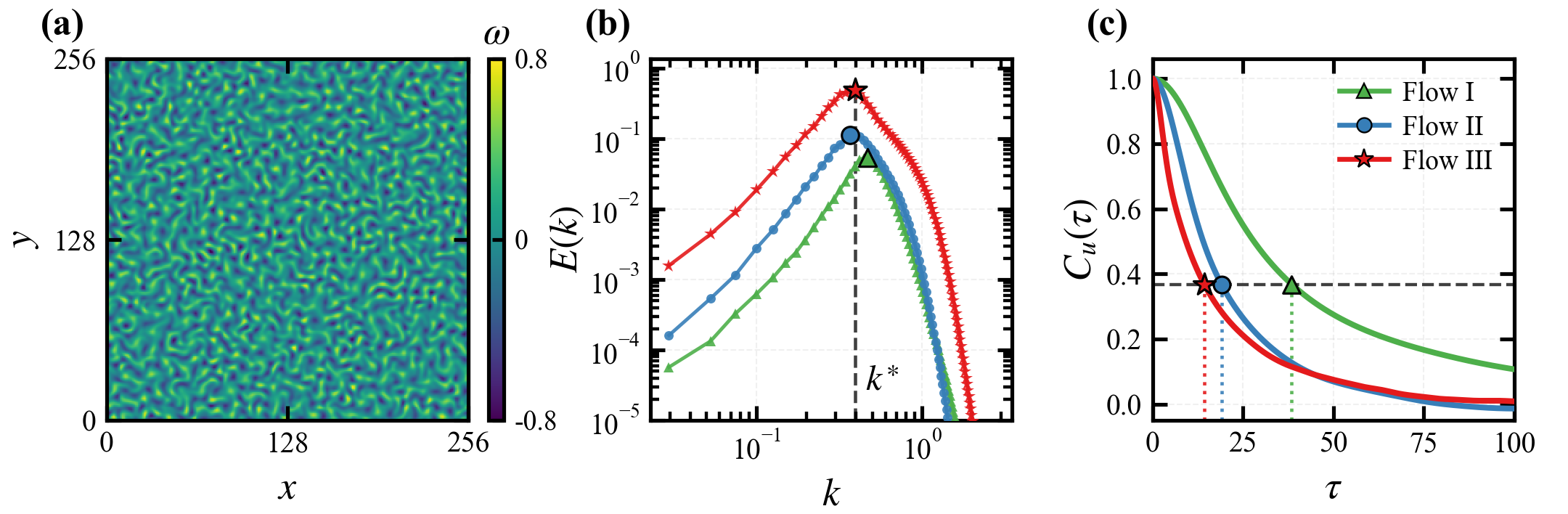}
    \caption{\textbf{Statistical properties of steady-state active turbulence.}
    (a) Steady-state vorticity snapshot $\omega$ for $(\eta,\eta_1,\alpha,\beta)=(1,1,-0.01,1)$.
    (b) Time-averaged kinetic-energy spectra $E(k)$ for three representative TTSH flows; outlined symbols mark the spectral peaks $k^\ast$ defining the characteristic vortex size $\Lambda=2\pi/k^\ast$, with the vertical dashed line indicating $k^\ast$ for Flow~III as a reference.
    (c) Eulerian velocity autocorrelation functions $C_u(\tau)$ for the same flows; intersections with the horizontal dashed line $C_u=1/e$ (vertical dotted lines) define the Eulerian correlation times $\tau_f$ ($\tau_f=38.52$, $19.07$, and $14.31$ for Flows~I--III, respectively).
    In all cases $\lambda_0=3.5$, $L_x=L_y=256$, and statistics are averaged in the statistically stationary state ($t\ge 3000$).
    The TTSH parameters $(\eta,\eta_1,\alpha,\beta)$ in (b) and (c) are $(0.7,1,-0.2,8)$ for Flow~I (green triangles), $(0.7,1,-0.01,1)$ for Flow~II (blue circles), and $(1,1,-0.25,1)$ for Flow~III (red stars).}
    \label{fig:01}
\end{figure*}

We consider a two-dimensional suspension of passive particles interacting through a short-range Morse potential and advected by a Toner--Tu--Swift--Hohenberg (TTSH) turbulent flow. The particles undergo overdamped motion and exert no feedback on the flow. This one-way coupling allows us to isolate the effects of active turbulence on particle aggregation.

The position $\mathbf r_i$ of particle $i$ evolves according to
\begin{equation}
\dot{\mathbf r}_i
=\mathbf u(\mathbf r_i,t)
+\frac{1}{\gamma}\sum_{j\neq i}\mathbf F_{ij}
+\sqrt{\frac{2k_{\mathrm{B}}T}{\gamma}}\,\boldsymbol{\xi}_i(t),
\label{eq:langevin}
\end{equation}
where $\gamma$ is the particle friction coefficient. The first term describes advection by the local flow velocity $\mathbf u(\mathbf r_i,t)$. The second term accounts for interparticle interactions through the Morse force
\begin{equation}
\mathbf F_{ij} =2D_e\kappa \left[e^{-2\kappa(r_{ij}-r_e)} -e^{-\kappa(r_{ij}-r_e)}\right] \frac{\mathbf r_i-\mathbf r_j}{r_{ij}},
\label{eq:morse}
\end{equation}
where $r_{ij}=|\mathbf r_i-\mathbf r_j|$ is the interparticle distance, $D_e$ is the potential well depth characterizing particle cohesion, $r_e$ is the equilibrium separation, and $\kappa$ sets the inverse interaction range. The last term in Eq.~\eqref{eq:langevin} describes thermal fluctuations at temperature $T$, with $\boldsymbol{\xi}_i(t)$ being zero-mean Gaussian white noise satisfying $\left\langle \xi_i^\mu(t)\xi_j^\nu(t') \right\rangle =\delta_{ij}\delta^{\mu\nu}\delta(t-t')$.

The active turbulent velocity field $\mathbf u(\mathbf r,t)$ is governed by the incompressible TTSH equation~\cite{Wensink2012,Dunkel2013PRL,Dunkel2013NJP,James2018PRF},
\begin{equation}
\begin{aligned}
\partial_t\mathbf u+\lambda_0(\mathbf u\cdot\nabla)\mathbf u &=-\nabla\Pi-\alpha\mathbf u-\beta|\mathbf u|^2\mathbf u\\
&\quad{-}\eta\nabla^2\mathbf u-\eta_1\nabla^4\mathbf u,
\end{aligned}
\label{eq:TTSH}
\end{equation}
where the pressure $\Pi$ enforces incompressibility, $\nabla\cdot\mathbf u=0$. The coefficient $\lambda_0$ controls the strength of nonlinear self-advection~\cite{TonerTu1995,TonerTu1998}, with $\lambda_0>1$ for pusher-type microswimmers, such as \textit{Bacillus subtilis}, and $\lambda_0<1$ for pullers~\cite{Wensink2012}. For $\alpha<0$ and $\beta>0$, the linear term $-\alpha\mathbf u$ destabilizes the quiescent state and injects energy into the flow, while the cubic term $-\beta|\mathbf u|^2\mathbf u$ limits the velocity amplitude. The two gradient terms govern spatial scale selection: for $\eta>0$ and $\eta_1>0$, the term $-\eta\nabla^2\mathbf u$ amplifies spatial perturbations, whereas $-\eta_1\nabla^4\mathbf u$ suppresses short-wavelength fluctuations. Their competition selects a characteristic flow length scale~\cite{SwiftHohenberg1977,Dunkel2013NJP}. Together, these terms sustain statistically stationary active turbulence characterized by continuously evolving vortices and jets [Fig.~\ref{fig:01}(a)].

We express lengths, energies, and times in units of the particle diameter $a$, the reference Morse well depth $E_0$, and $t_0=\gamma a^2/E_0$, respectively, and set $a=E_0=\gamma=1$. Throughout this work, we fix the Morse interaction parameters at $r_e=1.12a$ and $\kappa=4a^{-1}$, with a cutoff distance $r_d=2.5a$, beyond which the pair force is truncated to zero. The well depth is set to $D_e=1$ unless otherwise stated, with additional simulations at $D_e=0.5$ and $2$ to examine the influence of particle cohesion. For the active flow, we fix $\lambda_0=3.5$, corresponding to a suspension of pushers, and vary $\alpha$, $\beta$, $\eta$, and $\eta_1$ to generate turbulent flows with different statistical properties. We set $k_{\mathrm{B}}T=0$ to isolate the effects of active turbulence, while reference simulations driven solely by thermal noise are performed without flow advection ($\mathbf u=\mathbf 0$).

Simulations are performed in a doubly periodic square domain. The TTSH equation is solved in its vorticity form using isotropic central finite differences~\cite{Thampi2013} and explicit Euler time integration with a time step $\Delta t_f=0.002$ (see Sec.~S1 of the Supplemental Material~\cite{SM} for numerical details). For each set of flow parameters, the flow is first evolved without particles until $t=3000$ to reach statistical stationarity. The particles are then randomly distributed throughout the domain (defining $t=0$ for particle dynamics) with a minimum center-to-center separation of $0.8a$ and evolved according to Eq.~\eqref{eq:langevin} using an explicit Euler scheme (Euler--Maruyama for $k_{\mathrm{B}}T>0$) with a time step $\Delta t_p=0.001$. The local advecting velocity is sampled from the nearest flow grid point without spatial interpolation. The state diagram is constructed using $N=6000$ particles in a $128\times128$ domain, while the analyses of aggregation dynamics, coarsening, and cluster transport are primarily performed in a $256\times256$ domain with $N=24000$ particles, both at a particle number density of $\rho=0.366$.

Clusters are identified using the AMEP package~\cite{Hecht2025}: two particles are considered connected if their separation is less than $1.3a$, and a cluster is defined as a connected group of at least six particles. Steady-state observables, including the cage-relative self-intermediate scattering function $F_s^{\mathrm{cr}}$ and the cluster-number-normalized cluster-size distribution $P(s)$, are averaged over stationary time origins, whereas time-dependent observables are averaged over at least $20$ independent initial particle configurations.

To relate particle aggregation to the underlying flow properties, we characterize active turbulence by three statistical quantities describing its velocity amplitude, characteristic length scale, and temporal correlations. The root-mean-square velocity $u_{\mathrm{rms}}=\langle|\mathbf u|^2\rangle^{1/2}$ (where $\langle\cdot\rangle$ denotes a steady-state space-time average) characterizes the flow intensity. The peak position $k^\ast$ of the time-averaged, shell-summed kinetic-energy spectrum $E(k)$ defines the characteristic vortex size $\Lambda=2\pi/k^\ast$ [Fig.~\ref{fig:01}(b)]. The Eulerian correlation time $\tau_f$ is defined by the decay of $C_u(\tau)=\langle\mathbf u(\mathbf r,t)\cdot\mathbf u(\mathbf r,t+\tau)\rangle/\langle|\mathbf u|^2\rangle$ to $1/e$ and characterizes the persistence of the flow velocity at a fixed spatial position [Fig.~\ref{fig:01}(c)]. These quantities provide the basis for connecting the spatiotemporal properties of active turbulence to particle aggregation and structural organization.

\section{Emerging structures and the tearing number}
\label{sec:states}

\begin{figure*}[htbp]
    \centering
    \includegraphics[width=\linewidth]{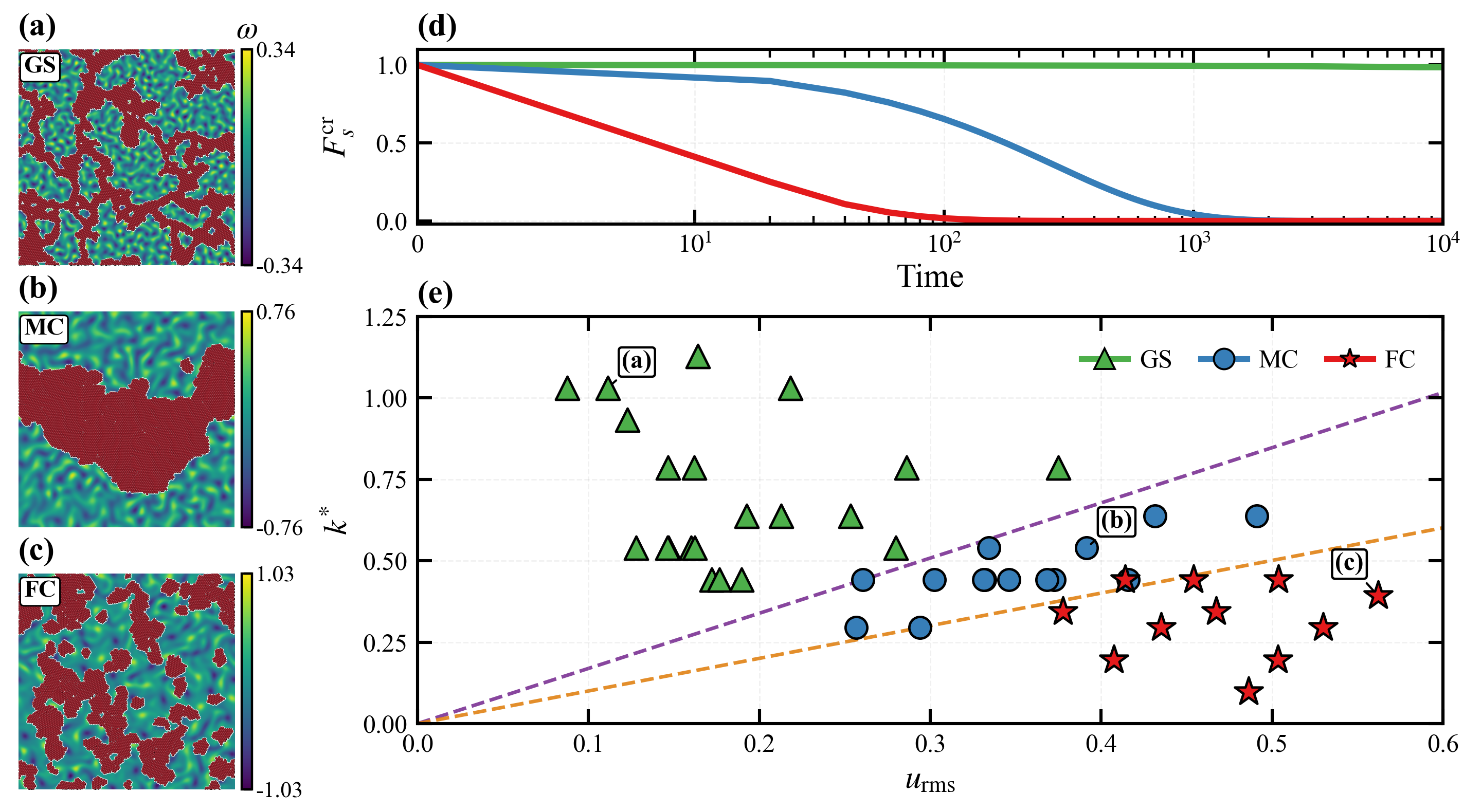}
    \caption{\textbf{Emerging structures and their organization by the tearing number.}
    (a)--(c) Representative steady-state configurations of the gel state (GS), the macroscopic-cluster state (MC), and the finite-cluster state (FC), respectively, with $(\eta,\eta_1,\alpha,\beta)=(0.2,0.064,-0.02,8)$, $(1,1,-0.01,1)$, and $(1,1,-0.25,1)$. Particles (red) are superimposed on the vorticity field $\omega$ of the active turbulent flow.
    (d) Cage-relative self-intermediate scattering function $F_s^{\mathrm{cr}}(k,t)$ at $k=|\mathbf{k}|=2\pi/a$ for a representative system in each state.
    (e) State diagram in the $(u_{\mathrm{rms}},k^{*})$ plane for $D_e=1$. Green triangles, blue circles, and red stars denote GS, MC, and FC, respectively. Dashed lines indicate contours of constant tearing number $Ta$, and boxed labels mark the three states shown in (a)--(c).}
    \label{fig:02}
\end{figure*}

The aggregation of passive attractive particles in active turbulence is governed by two competing effects of the flow: it transports aggregates into contact, promoting their fusion, but also deforms and potentially disrupts them through spatial velocity variations. To understand how these competing effects shape the long-time organization of the particles, we examine the steady-state configurations in Figs.~\ref{fig:02}(a)--\ref{fig:02}(c), which reveal three distinct morphologies despite identical interparticle interactions. The particles can form a spatially extended, gel-like network of interconnected thin strands enclosing particle-depleted regions~\cite{Zaccarelli2007} [Fig.~\ref{fig:02}(a)]. Under other flow conditions, the particles organize into a macroscopic compact cluster containing a substantial fraction of the particles and coexisting with smaller aggregates [Fig.~\ref{fig:02}(b)]. Alternatively, the system consists of a dispersed population of finite clusters, with no dominant macroscopic aggregate [Fig.~\ref{fig:02}(c)]. These distinct morphologies highlight the crucial role of active turbulence in determining the collective organization of attractive particles. We accordingly refer to these states as the gel state (GS), the macroscopic-cluster state (MC), and the finite-cluster state (FC).

To distinguish the dynamics underlying these structures, we characterize particle rearrangements using the cage-relative self-intermediate scattering function~\cite{Illing2017,Vivek2017,Shiba2018,FlennerSzamel2019},
\begin{equation}
F_s^{\mathrm{cr}}(k,t)=\frac{1}{N} \left\langle\sum_i e^{i\mathbf{k}\cdot\delta\mathbf r_i^{\mathrm{cr}}(t)} \right\rangle,
\label{eq:FsCR}
\end{equation}
where the cage-relative displacement is defined as
\begin{equation}
\delta\mathbf r_i^{\mathrm{cr}}(t) =[\mathbf r_i(t)-\mathbf r_i(0)] -\frac{1}{N_{nn}(i)} \sum_{n=1}^{N_{nn}(i)} [\mathbf r_n(t)-\mathbf r_n(0)].
\label{eq:drCR}
\end{equation}
Here, the sum runs over the $N_{nn}(i)$ neighbors of particle $i$, identified as particles within a distance $1.4a$ at $t=0$, and $\langle\cdot\rangle$ denotes an average over time origins in the steady state. By subtracting the mean displacement of the initial neighbors, this quantity removes collective translational motion and probes local structural relaxation.
Figure~\ref{fig:02}(d) reveals markedly different relaxation behaviors for the three structures. For the gel-like network, $F_s^{\mathrm{cr}}$ remains close to unity throughout the observation time, indicating that local particle rearrangements are strongly suppressed. In contrast, the structures dominated by a macroscopic cluster and by finite clusters exhibit slow and rapid relaxation, respectively. To distinguish the latter two quantitatively, we define the structural relaxation time $\tau_c$ through $F_s^{\mathrm{cr}}(k,\tau_c)=e^{-1}$ at $k=|\mathbf{k}|=2\pi/a$, corresponding to the particle length scale, and classify configurations with $\tau_c\geq100\,t_0$ and $\tau_c<100\,t_0$ as MC and FC, respectively. This criterion provides an operational distinction between the two states, rather than identifying a sharp dynamical transition.

To identify the characteristic properties of active turbulence that govern state selection, we vary the TTSH parameters, thereby changing both the rms flow velocity $u_{\rm rms}$ and the characteristic vortex size $\Lambda=2\pi/k^{*}$. Remarkably, the resulting state diagram in the $(u_{\rm rms},k^{*})$ plane exhibits a simple structure, with the boundaries between the three states approximately following straight lines through the origin [Fig.~\ref{fig:02}(e)]. This observation suggests that state selection is governed not by either flow quantity alone but by their ratio $u_{\rm rms}/k^{*}$, or equivalently, their product $u_{\rm rms}\Lambda$. 

To understand the physical origin of this scaling, we consider the competition between flow-induced tearing and particle cohesion. To this end, we compare the force exerted by the flow on a cluster with the cohesive force resisting its breakup~\cite{Zaccone2009,Babler2012}. Since uniform translation and rigid rotation preserve interparticle distances, we focus on the deforming component of the flow, characterized by a strain rate $\dot\epsilon\sim u_{\rm rms}/\Lambda$. Consider a compact cluster of radius $R$ and internal particle number density $\rho_{\rm in}$. For a cluster smaller than the characteristic vortex size, the strain-induced velocity difference at a distance $r$ from its center scales as $\dot\epsilon r$. The drag force accumulated over the $\sim\rho_{\rm in}R^2$ particles in one half of the cluster therefore scales as $F_{\rm pull}\sim\gamma\rho_{\rm in}\dot\epsilon R^3$. This force is opposed by the cohesive interactions between particles across the section separating the two halves, giving a resisting force $F_{\rm coh}\sim\Sigma_y R$, where $\Sigma_y$ is the effective cohesive strength per unit length. Since each Morse bond has a maximum attractive force scaling as $\kappa D_e$ and the linear density of bonds across the section scales as $\rho_{\rm in}^{1/2}$, we have $\Sigma_y\sim\rho_{\rm in}^{1/2}\kappa D_e$. For compact clusters whose local packing is set by the equilibrium separation $r_e\sim a$ ($\rho_{\mathrm{in}}\sim a^{-2}$), this gives $\Sigma_y\sim(\kappa a)\,\rho_{\mathrm{in}}D_e$. Absorbing the fixed factor $\kappa a$ into the scaling prefactor, the factors of $\rho_{\mathrm{in}}$ cancel in the force ratio, yielding a size-dependent tearing ratio
\begin{equation}
T(R)=\frac{F_{\rm pull}}{F_{\rm coh}} \sim\frac{\gamma u_{\rm rms}R^2}{D_e\Lambda}.
\label{eq:TR}
\end{equation}
Equation~\eqref{eq:TR} suggests that larger clusters are increasingly susceptible to flow-induced tearing as long as the deforming flow remains spatially coherent across their extent. For clusters extending beyond the vortex size, however, the velocity variations are no longer coherent over the entire cluster, and the accumulated drag is not expected to retain the same size dependence. Taking $R\sim\Lambda$ as the characteristic scale of coherent tearing, we define a tearing number
\begin{equation}
Ta\equiv\frac{\gamma u_{\rm rms}\Lambda}{D_e},
\label{eq:Ta}
\end{equation}
which estimates the relative strength of flow-induced tearing and particle cohesion at the characteristic vortex scale.

The tearing number thus provides a physical basis for the simple structure of the state diagram. At fixed $D_e$, $Ta\propto u_{\rm rms}/k^{*}$, so that contours of constant $Ta$ are straight lines through the origin of the $(u_{\rm rms},k^{*})$ plane, closely following the observed state boundaries [Fig.~\ref{fig:02}(e)]. This organization persists upon varying the Morse well depth, although the empirical state boundaries shift by up to approximately $24\%$ relative to those at $D_e=1$, and different states occupy overlapping ranges of $Ta$ near the boundaries (see Sec.~S2, Fig.~S1, and Tables~S1--S4 in the Supplemental Material~\cite{SM}). These deviations may reflect nonlinear changes in aggregate structure and effective cohesive resistance with $D_e$, as well as flow details not captured by $u_{\rm rms}$ and $\Lambda$ alone. Thus, while $Ta$ does not define sharp critical thresholds, it captures the overall progression of emerging structures across flow amplitudes, vortex sizes, and particle cohesion.

The emergence of the three states can be understood in terms of the structural dependence of aggregate resistance to tearing. At small $Ta$, the flow is too weak to disrupt even the thin strands formed during aggregation. The resulting gel-like network remains kinetically arrested, with particles largely retaining their local neighbors. At intermediate $Ta$, flow-induced tearing breaks the strands and releases smaller aggregates without significantly disrupting compact clusters. The released aggregates are transported into contact by the flow and subsequently fuse, enabling macroscopic coarsening. Once a macroscopic cluster forms, structural rearrangements occur predominantly near its boundary through the detachment and reattachment of smaller aggregates, accounting for the slow decay of $F_s^{\mathrm{cr}}$. At sufficiently large $Ta$, tearing becomes strong enough to fragment even compact clusters. Fragmentation then competes with fusion, suppressing macroscopic growth and sustaining a dynamic population of finite clusters (Sec.~\ref{subsec:dfsc}). The continual structural rearrangements in this state give rise to the rapid decay of $F_s^{\mathrm{cr}}$. Near the boundary between the MC and FC states, however, coarsening persists over an extended time window, with fragmentation progressively altering the growth kinetics (Sec.~\ref{sec:coarsening}).

A key finding is that flow-induced tearing plays a dual role in the organization of attractive particles: moderate tearing releases the system from kinetic arrest and enables macroscopic coarsening, whereas stronger tearing suppresses coarsening by fragmenting compact clusters. These qualitatively distinct outcomes are organized by a single dimensionless parameter, the tearing number, which combines the characteristic velocity and length scales of active turbulence with particle cohesion. While this parameter captures the mechanical competition underlying long-time state selection, the pathways toward these states are also shaped by the spatiotemporal correlations of the flow, as we examine next.

\section{Flow-driven multistage aggregation dynamics}

\begin{figure*}[htbp]
    \centering
    \includegraphics[width=\linewidth]{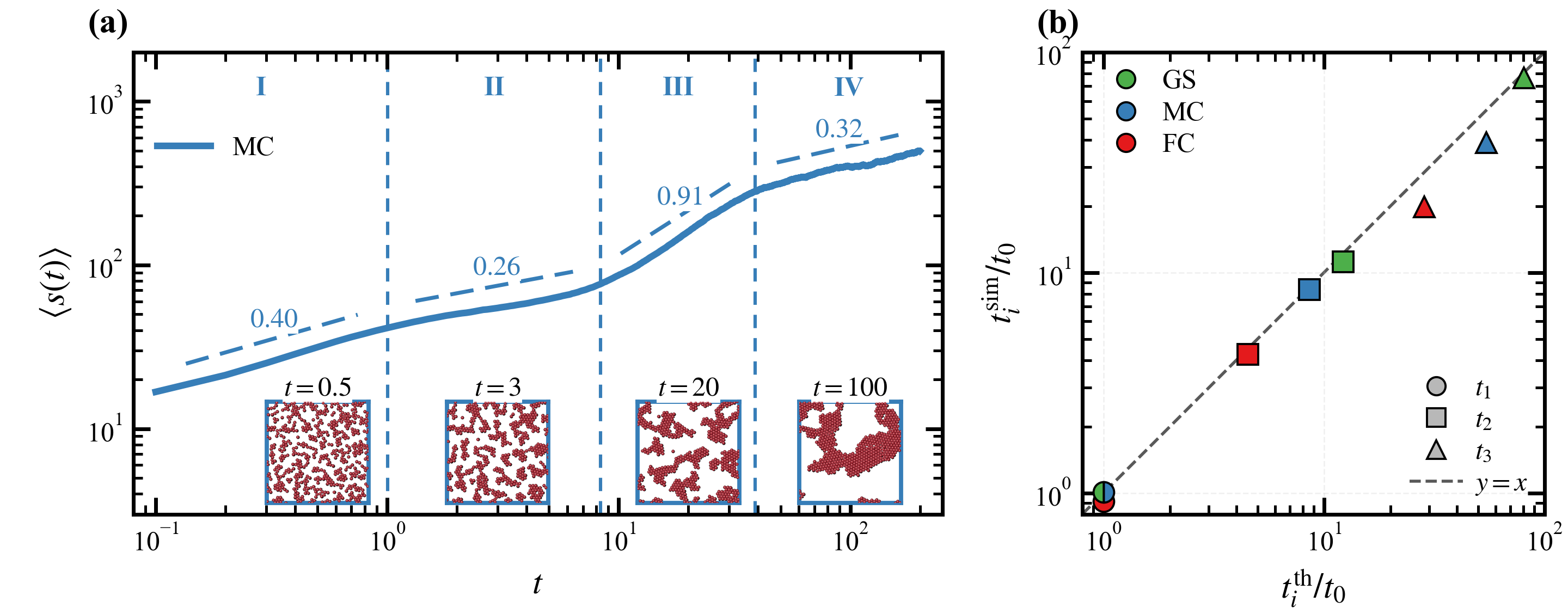}
    \caption{\textbf{Multistage aggregation dynamics and characteristic crossover times.}
    (a) Temporal evolution of the ensemble-averaged mean cluster size $\langle s(t)\rangle$ for a representative system in the MC state (Flow~II in Fig.~\ref{fig:01}). Vertical dashed lines mark the crossover times $t_1$, $t_2$, and $t_3$, extracted from a continuous four-segment fit of $\ln\langle s(t)\rangle$ versus $\ln t$, separating the four aggregation stages (I--IV). Insets show particle configurations within the same $40a\times40a$ observation window at $t=0.5$, $3$, $20$, and $100$.
    (b) Comparison of the crossover times $t_i^{\mathrm{sim}}$ extracted from simulations with the theoretical estimates $t_i^{\mathrm{th}}$ ($t_1=\tau_1$, $t_2=\tau_1+\tau_2$, and $t_3=\tau_3$) obtained from Eqs.~\eqref{eq:tau1}--\eqref{eq:tau3}. Different colors distinguish GS, MC, and FC, while circles, squares, and triangles denote $t_1$, $t_2$, and $t_3$, respectively. The diagonal dashed line indicates $t_i^{\mathrm{sim}}=t_i^{\mathrm{th}}$. All times are measured from the initial release of the particles and expressed in units of $t_0$.}
    \label{fig:03}
\end{figure*}

While the tearing number organizes the long-time states, the kinetic pathways toward these states also reflect the finite temporal correlations of active turbulence. Unlike thermal white noise, the active flow transports clusters coherently over finite time intervals, introducing characteristic timescales into the aggregation process. Despite their distinct long-time structures, systems in all three states exhibit a common four-stage aggregation pathway when initialized with randomly distributed particles. Figure~\ref{fig:03}(a) illustrates this behavior for the MC state, where the evolution of the mean cluster size $\langle s(t)\rangle$ reveals four successive stages: initial growth, slow growth, accelerated growth, and subsequent slowdown. To characterize these multistage dynamics, we extract three crossover times, $t_1$, $t_2$, and $t_3$, from continuous four-segment fits of $\ln\langle s(t)\rangle$ versus $\ln t$. These times provide operational estimates of gradual kinetic crossovers rather than sharp transitions. Below, we rationalize the four stages by relating the crossover times to the characteristic timescales of local attraction and flow-mediated cluster transport.

In stage~I, aggregation is dominated by local interparticle attraction, which brings neighboring particles within the interaction range into small clusters. To estimate the characteristic time for this process, we neglect flow advection and assume that the attractive forces from the $N_{\mathrm{eff}}=\pi\rho r_d^2$ particles within the interaction cutoff $r_d$ act coherently. The effective radial motion is then approximated by $\gamma \dot{r} \simeq -N_{\mathrm{eff}}F_{\mathrm{M}}(r)$, where $F_{\mathrm{M}}(r) = 2\kappa D_e\left[e^{-\kappa(r-r_e)}-e^{-2\kappa(r-r_e)}\right]$ is the magnitude of the attractive Morse force for $r>r_e$. Assuming that the particles initially contained within a circular region of radius $r_d$ aggregate into a compact cluster of radius $R_0$, particle conservation gives $R_0=r_d\sqrt{\rho/\rho_{\rm in}}$, with $\rho_{\rm in}\simeq a^{-2}$ being the internal number density of the cluster. Integrating this radial equation of motion from $r=r_d$ to $r=R_0$ yields an estimate of the cluster-formation time,
\begin{equation}
    \tau_1 \simeq \frac{\gamma}{2N_{\mathrm{eff}}\kappa^2D_e} \left[ e^{\kappa(r-r_e)}  +\ln\!\left(e^{\kappa(r-r_e)}-1\right) \right]_{R_0}^{r_d}.
    \label{eq:tau1}
\end{equation}
Once these small clusters have formed, further aggregation requires their transport into contact. This gives rise to stage~II, during which the clusters are advected by the flow but their sizes grow only slowly because encounters have yet to occur. For an initially homogeneous particle distribution, the typical center-to-center separation between newly formed clusters is estimated as $2r_d$, giving a surface-to-surface separation $d_s\simeq 2\left(r_d-R_0\right)$. Taking the characteristic relative approach velocity to be of order $u_{\mathrm{rms}}$, we estimate the time required for neighboring clusters to come into contact as
\begin{equation}
    \tau_2\simeq\frac{d_s}{u_{\mathrm{rms}}} =\frac{2\left(r_d-R_0\right)}{u_{\mathrm{rms}}}.
    \label{eq:tau2}
\end{equation}

The onset of cluster encounters leads to stage~III, during which persistent flow transport promotes successive fusion events and accelerates cluster growth. Unlike the local aggregation in stage~I, this rapid growth relies on the temporal coherence of the advecting flow and is therefore expected to persist only over a finite time. To estimate when this stage ends, we draw on the transport of noninteracting tracers in statistically stationary active turbulence, for which the crossover from ballistic to diffusive motion has been associated with the characteristic timescale~\cite{SanjayJoy}
\begin{equation}
    \tau_3\simeq\frac{\Lambda}{u_{\mathrm{rms}}}.
    \label{eq:tau3}
\end{equation}
Since the clusters initially formed in stage~I are much smaller than the characteristic vortex size ($R_0\ll\Lambda$), their transport is expected to resemble that of passive tracers. We therefore use $\tau_3$ as an estimate of the effective flow memory experienced by the clusters and associate the end of stage~III with the crossover to diffusive transport. Note that this timescale characterizes the persistence of the flow velocity sampled along particle trajectories, rather than the Eulerian correlation time $\tau_f$ measured at a fixed spatial position [Fig.~\ref{fig:01}(c)]. As coherent transport gives way to diffusive motion, cluster growth slows down, marking the onset of stage~IV.

Combining these characteristic timescales, we obtain the three crossover times, measured from the initial release of the particles, $t_1=\tau_1$, $t_2=\tau_1+\tau_2$, and $t_3=\tau_3$. Figure~\ref{fig:03}(b) compares these estimates with the crossover times extracted from simulations for the three states. The estimates capture the magnitudes of $t_1$ and $t_2$ as well as the relative ordering of $t_3$ across the three states, lending support to the physical interpretation of the multistage aggregation pathway.
These results reveal a distinct role of the temporal correlations of active turbulence in particle aggregation. While local attraction initiates cluster formation, persistent flow transport promotes subsequent cluster encounters and opens a transient window of rapid fusion, whose upper time limit is associated with the flow memory timescale $\Lambda/u_{\mathrm{rms}}$. Thus, although the tearing number organizes the long-time structures, the aggregation kinetics preceding their formation retain a signature of the temporal structure of the flow. 

\section{Size-dependent transport controls late-stage coarsening}
\label{sec:coarsening}

We have shown that the finite memory of active turbulence facilitates early cluster fusion through coherent transport. On timescales longer than the characteristic flow memory time $\Lambda/u_{\rm rms}$, however, cluster transport is expected to cross over from coherent advection to diffusive motion analogous to that under thermal noise, as suggested by the preceding analysis. Does this similarity in long-time cluster motion imply similar coarsening kinetics? Here, we show that even after temporal correlations have decayed, the spatial correlations of active turbulence impart a distinct size dependence to cluster diffusivity, leading to coarsening laws that differ from those under thermal noise.

\begin{figure*}[t]
    \centering    
    \includegraphics[width=\linewidth]{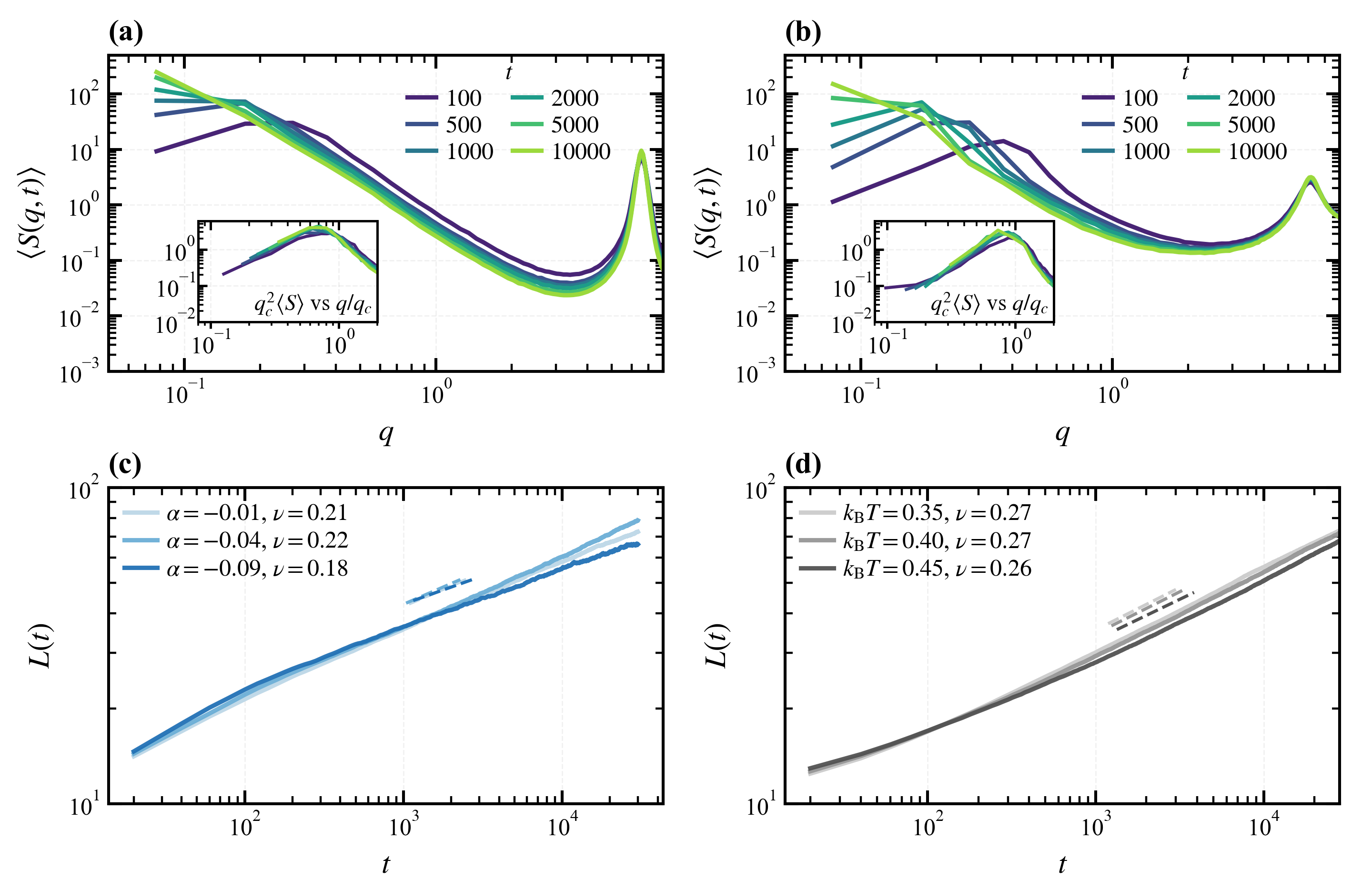}
\caption{\textbf{Late-stage coarsening under active turbulence and thermal noise.}
(a) Radially averaged structure factor $\langle S(q,t)\rangle$ at successive times under active turbulence with $\alpha=-0.04$. The peak at large $q$ corresponds to the characteristic interparticle spacing. Inset: rescaled structure factor $q_c^2\langle S(q,t)\rangle$ versus $q/q_c$, with $q_c(t)=2\pi/L(t)$, demonstrating dynamic scaling.
(b) Same as (a) for particles driven by thermal noise at $k_BT=0.40$.
(c) Temporal evolution of the characteristic length $L(t)$, defined in Eq.~\eqref{eq:characterize}, under active turbulence with $\alpha=-0.01$, $-0.04$, and $-0.09$.
(d) Same as (c) under thermal noise at $k_BT=0.35$, $0.40$, and $0.45$.
Dashed lines in (c) and (d) indicate fitted slopes (shifted vertically for clarity), extracted from unweighted linear fits of $\ln L(t)$ versus $\ln t$ from $t=500$ until $L(t)$ first reaches $0.2\,L_{\mathrm{box}}$ within the self-similar coarsening regime. The remaining flow parameters in (a) and (c) are $\beta=\eta=\eta_1=1$.}
\label{fig:04}
\end{figure*}

To this end, we focus on the MC state, where flow-induced tearing disrupts thin strands but leaves compact clusters largely intact (Sec.~\ref{sec:states}). Growth thus proceeds predominantly through successive cluster fusion events until the characteristic cluster size becomes comparable to the system size. To quantify the coarsening kinetics, we first examine whether the structural evolution is self-similar, such that the cluster morphology at different times is characterized by a single growing length scale $L(t)$. In two dimensions, this dynamic scaling is reflected in the structure factor through $q_c^2S(q,t)=F(q/q_c)$~\cite{Furukawa1985,Carpineti1992}, where $q_c(t)=2\pi/L(t)$ and $F$ is a time-independent scaling function. We extract $L(t)$ from the inverse normalized first moment of the structure factor~\cite{Hecht2025},
\begin{equation}
    L(t)=2\pi\, \frac{\int_{2\pi/L_{\rm box}}^{q_{\rm cut}}S(q,t)\,dq} {\int_{2\pi/L_{\rm box}}^{q_{\rm cut}}q\,S(q,t)\,dq},
    \label{eq:characterize}
\end{equation}
where $L_{\rm box}$ is the system size and the upper cutoff $q_{\mathrm{cut}}=0.8a^{-1}$ is chosen to exclude small-scale structural features unrelated to cluster coarsening. Under both active turbulence [Fig.~\ref{fig:04}(a)] and thermal noise [Fig.~\ref{fig:04}(b)], the rescaled structure factors at successive times collapse onto their respective master curves (see also Sec.~S3 and Fig.~S2 in the Supplemental Material~\cite{SM}), demonstrating self-similar structural evolution in both systems and providing a common basis for comparing their coarsening laws.

Despite this common scaling behavior, active turbulence and thermal noise give rise to distinct coarsening laws, $L(t)\sim t^\nu$. Within the self-similar regime, active flows yield $\nu=0.21$ and $0.22$ for $\alpha=-0.01$ and $-0.04$, respectively, while the stronger driving $\alpha=-0.09$ near the FC boundary gives a smaller effective exponent, $\nu=0.18$, accompanied by late-time slowdown and enhanced fluctuations [Fig.~\ref{fig:04}(c)]. In contrast, thermal noise yields systematically larger exponents, $\nu=0.26$--$0.27$, over the temperature range $k_BT=0.35$--$0.45$ [Fig.~\ref{fig:04}(d)]. Thus, although clusters undergo diffusive motion under both types of driving, their collective growth follows different scaling laws. This difference is particularly intriguing given that coarsening in both systems proceeds predominantly through the same microscopic process: clusters diffuse into contact and fuse. As we show below, the distinction originates from the size dependence of cluster diffusivity, through which the spatial correlations of active turbulence remain imprinted on the collective growth kinetics, while stronger tearing near the FC boundary further slows growth.

To understand the origin of the different coarsening laws, we consider the elementary processes underlying cluster growth. When fragmentation is negligible, coarsening under both active turbulence and thermal noise proceeds through the diffusion and irreversible fusion of clusters~\cite{BinderStauffer1974}. The essential difference between the two types of driving lies in their spatial structure: thermal noise acts independently on individual particles, whereas the active flow is spatially correlated over the characteristic vortex size $\Lambda$. These correlations can alter the size dependence of cluster mobility and thereby modify the collective growth law.
To establish this connection quantitatively, we consider compact clusters in the self-similar coarsening regime, where both the characteristic cluster radius $R$ and the typical separation between neighboring clusters scale with the growing length $L$. The characteristic time for a cluster to encounter a neighboring cluster thus scales as $t\sim L^2/D(R)$, where $D(R)$ is the cluster diffusivity. If the diffusivity decreases with cluster size as $D(R)\sim R^{-p}$, the characteristic length grows as $L(t)\sim t^\nu$, with
\begin{equation}
    \nu=\frac{1}{p+2}.
    \label{eq:coarsening_exp}
\end{equation}
A more detailed derivation based on the two-dimensional Smoluchowski coagulation equation~\cite{Smoluchowski1918,TorneyMcConnell1983} is provided in Sec.~S4 of the Supplemental Material~\cite{SM}. Related connections between cluster mobility and coarsening kinetics have been established in colloidal phase separation~\cite{TatenoYuanTanaka2025} and in active fluids~\cite{Laprade2026}. 

\begin{figure*}[t]
    \centering
    \includegraphics[width=\linewidth]{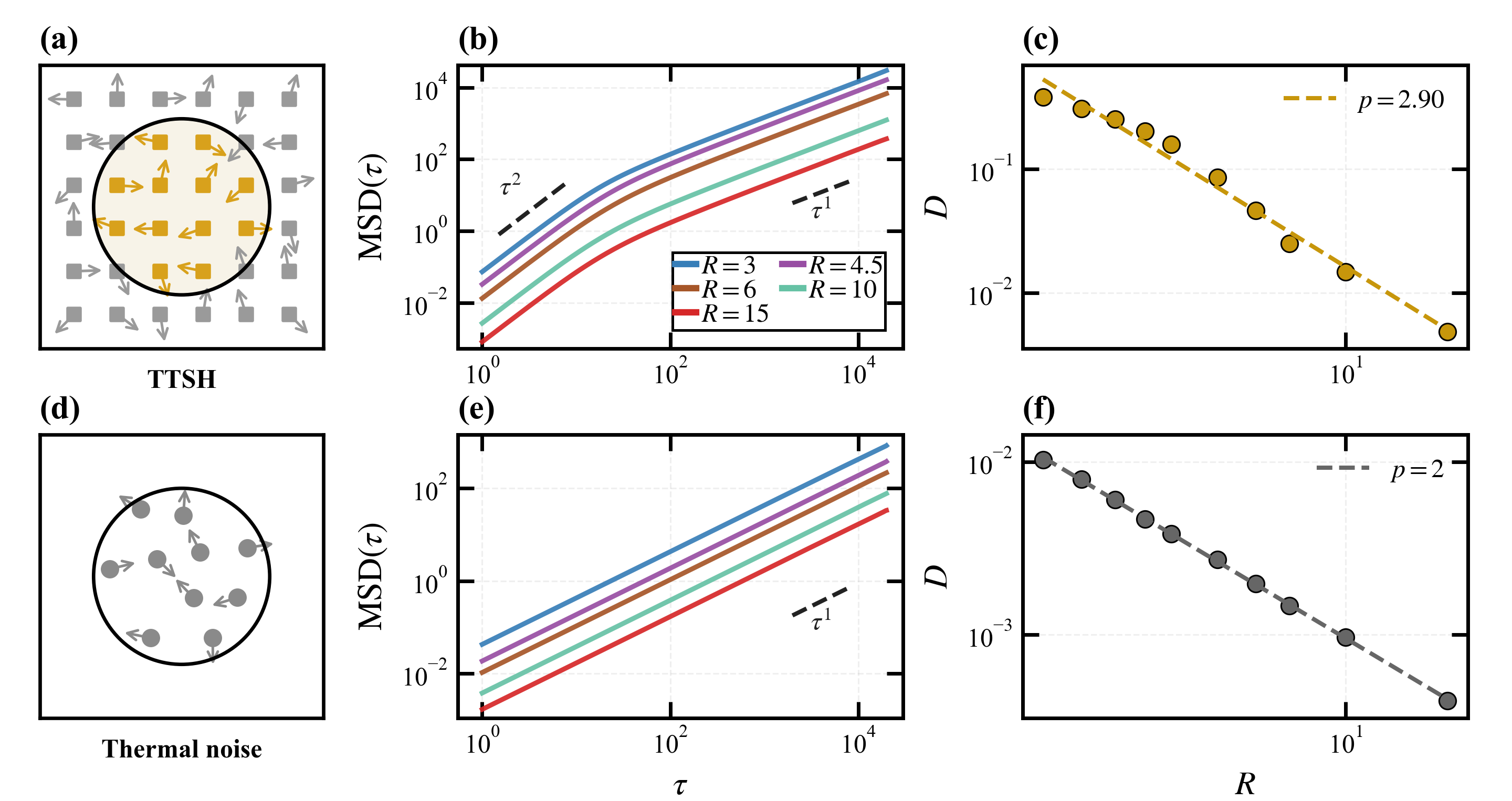}
    \caption{\textbf{Size-dependent transport of rigid disks under active turbulence and thermal noise.}
(a) Schematic of a rigid disk of radius $R$ advected by the flow velocity averaged over its area.
(b) Mean-squared displacement (MSD) as a function of lag time $\tau$ for disks with radii $R=3$--$15$ under active turbulence. Dashed lines indicate ballistic ($\mathrm{MSD}\sim\tau^2$) and diffusive ($\mathrm{MSD}\sim\tau$) scaling. (c) Diffusivity $D(R)$ as a function of disk radius $R$, extracted from linear fits of the MSD using Eq.~\eqref{eq:msd} over $\tau\in[200,2\times10^4]$ under active turbulence (and over the full diffusive range under thermal noise). The dashed line denotes a power-law fit $D(R)\sim R^{-p}$ over all ten radii $R\in[3,15]$. 
(d)--(f) Thermal counterparts of (a)--(c), with independent random forces acting on the lattice points within each disk. The active flow parameters are $\alpha=-0.01$ and $\beta=\eta=\eta_1=1$, while the thermal energy is $k_BT=0.3$. All MSD curves are averaged over $2000$ realizations with randomized initial disk positions across multiple flows at identical parameters (or independent thermal-noise runs).}
    \label{fig:05}
\end{figure*}

Equation~\eqref{eq:coarsening_exp} provides the corresponding scaling relation for diffusion-limited coalescence of compact clusters in two dimensions: the more rapidly the diffusivity decreases with cluster size, the smaller the coarsening exponent. An important implication of Eq.~\eqref{eq:coarsening_exp} is that the coarsening exponent can be predicted from independent measurements of cluster transport, without invoking the aggregation dynamics themselves. Following Ref.~\cite{TatenoYuanTanaka2025}, we probe the size dependence of transport using rigid disks of radius $R$ immersed in the same active turbulent flow [Fig.~\ref{fig:05}(a)]. Since the internal interparticle forces cancel pairwise, the center-of-mass velocity of an isolated cluster is determined by the flow velocity averaged over its constituent particles. A rigid disk retains this essential feature while excluding internal deformation and fragmentation, allowing us to isolate the transport of an intact cluster. At sufficiently long lag times, the mean-squared displacement of the disks grows linearly,
\begin{equation}
    \mathrm{MSD}(\tau)=4D(R)\tau,
    \label{eq:msd}
\end{equation}
confirming diffusive motion [Fig.~\ref{fig:05}(b)], as assumed in deriving Eq.~\eqref{eq:coarsening_exp}.

From this long-time diffusive regime, we extract the disk diffusivity $D(R)$ under active turbulence and fit $D(R)\sim R^{-p}$ over the investigated disk-size range ($R=3$--$15$), obtaining an effective transport exponent $p=2.90$ for $\alpha=-0.01$ [Fig.~\ref{fig:05}(c)], and $p=2.75$ and $2.57$ for $\alpha=-0.04$ and $-0.09$, respectively (Table~S5 in the Supplemental Material~\cite{SM}). Because active turbulence possesses a finite characteristic vortex scale $\Lambda$, these values represent effective exponents over the probed range of $R$ rather than an asymptotic scaling law for arbitrarily large $R/\Lambda$. We compare them with that of rigid disks driven by thermal noise, where independent random forces act on the $N_R\propto R^2$ lattice points within each disk [Fig.~\ref{fig:05}(d)]. In this case, the disk motion is diffusive over all lag times [Fig.~\ref{fig:05}(e)]; because the magnitude of the fluctuating net force scales as $N_R^{1/2}$ whereas the total friction scales as $N_R$, the center-of-mass diffusivity scales as $D(R)\sim N_R^{-1}\sim R^{-2}$, yielding $p=2$, in agreement with the numerical results [Fig.~\ref{fig:05}(f)]. Active turbulence thus produces a substantially steeper decrease in diffusivity with disk size ($p>2$) than under thermal noise. This stronger size dependence reflects the spatial organization of the active flow: whereas independent thermal fluctuations cancel only statistically upon spatial averaging, active turbulence consists of spatially correlated vortices and jets~\cite{Wensink2012}. As a disk grows to span vortical structures, oppositely directed velocities increasingly cancel in the spatial average, suppressing its translational motion over the investigated range of disk sizes.

The independently measured transport exponents enable a quantitative test of the proposed coarsening mechanism. For active flows with $\alpha=-0.01$ and $-0.04$, substituting $p=2.90$ and $2.75$ into Eq.~\eqref{eq:coarsening_exp} yields predicted coarsening exponents of $\nu=0.20$ and $0.21$, in close agreement with the measured values of $0.21$ and $0.22$, respectively. Similarly, the thermal transport exponent $p=2$ predicts $\nu=1/4$, consistent with the measured values of $0.26$--$0.27$ over the intermediate temperature range $k_BT=0.35$--$0.45$. The agreement under both types of driving supports a common diffusion-limited coalescence mechanism, with their distinct growth laws arising from the different size dependence of cluster diffusivity.

The validity of this transport-controlled description is limited, however, when the assumption of irreversible coalescence of compact clusters breaks down. For the stronger active flow with $\alpha=-0.09$, located just across the MC--FC boundary (Table~S2 in the Supplemental Material~\cite{SM}), the measured effective transport exponent $p=2.57$ predicts $\nu=0.22$, considerably larger than the observed value of $\nu=0.18$. Although the structural evolution remains approximately self-similar, the discrepancy indicates that size-dependent transport alone is insufficient to account for the coarsening kinetics. The late-time slowdown and enhanced fluctuations of $L(t)$ [Fig.~\ref{fig:04}(c)] are consistent with flow-induced tearing becoming increasingly important, thereby violating the assumption of irreversible cluster fusion. Under thermal noise, the $1/4$ scaling is likewise recovered only within the intermediate temperature window (Table~S5 in the Supplemental Material~\cite{SM}): at higher temperature ($k_{\mathrm{B}}T=0.50$), thermal dissociation of particles from clusters accompanies a reduction of the measured exponent to $\nu=0.22$, whereas at lower temperature ($k_{\mathrm{B}}T=0.30$), the measured exponent also decreases to $\nu=0.20$, possibly reflecting slower structural relaxation as thermal agitation weakens. Finally, although the fitted exponents exhibit some system-size dependence---particularly under active turbulence---the active coarsening exponents remain systematically smaller than their thermal counterparts across system sizes from $128\times128$ to $512\times512$ (see Sec.~S5 and Fig.~S3 in the Supplemental Material~\cite{SM}).

These results reveal a size-dependent role of active turbulence in particle aggregation. During early aggregation, small clusters are transported coherently by the flow, which facilitates their encounters and fusion. As clusters grow toward the vortex size, spatial averaging over the same flow structures causes their diffusivity to decrease more steeply with size than under thermal noise, leading to smaller coarsening exponents. Crucially, although cluster motion becomes normally diffusive at long times, its size dependence retains a signature of the spatial structure of the active flow. Within the present overdamped, free-draining particle model, this explains why coarsening under active turbulence cannot be reproduced by assigning a single effective temperature to the thermal reference system~\cite{Cugliandolo2011,SanjayJoyPRE}: changing the temperature rescales the thermal diffusivity but leaves its size-scaling exponent unchanged. At sufficiently large $Ta$, the role of the flow extends beyond modifying cluster transport to disrupting the clusters themselves, ultimately arresting macroscopic coarsening. We next examine how this competition between aggregation and tearing selects the characteristic cluster size and governs the steady-state cluster-size statistics.

\section{Finite-cluster state at strong tearing}
\label{subsec:dfsc}

\begin{figure*}[t]
    \centering
    \includegraphics[width=\linewidth]{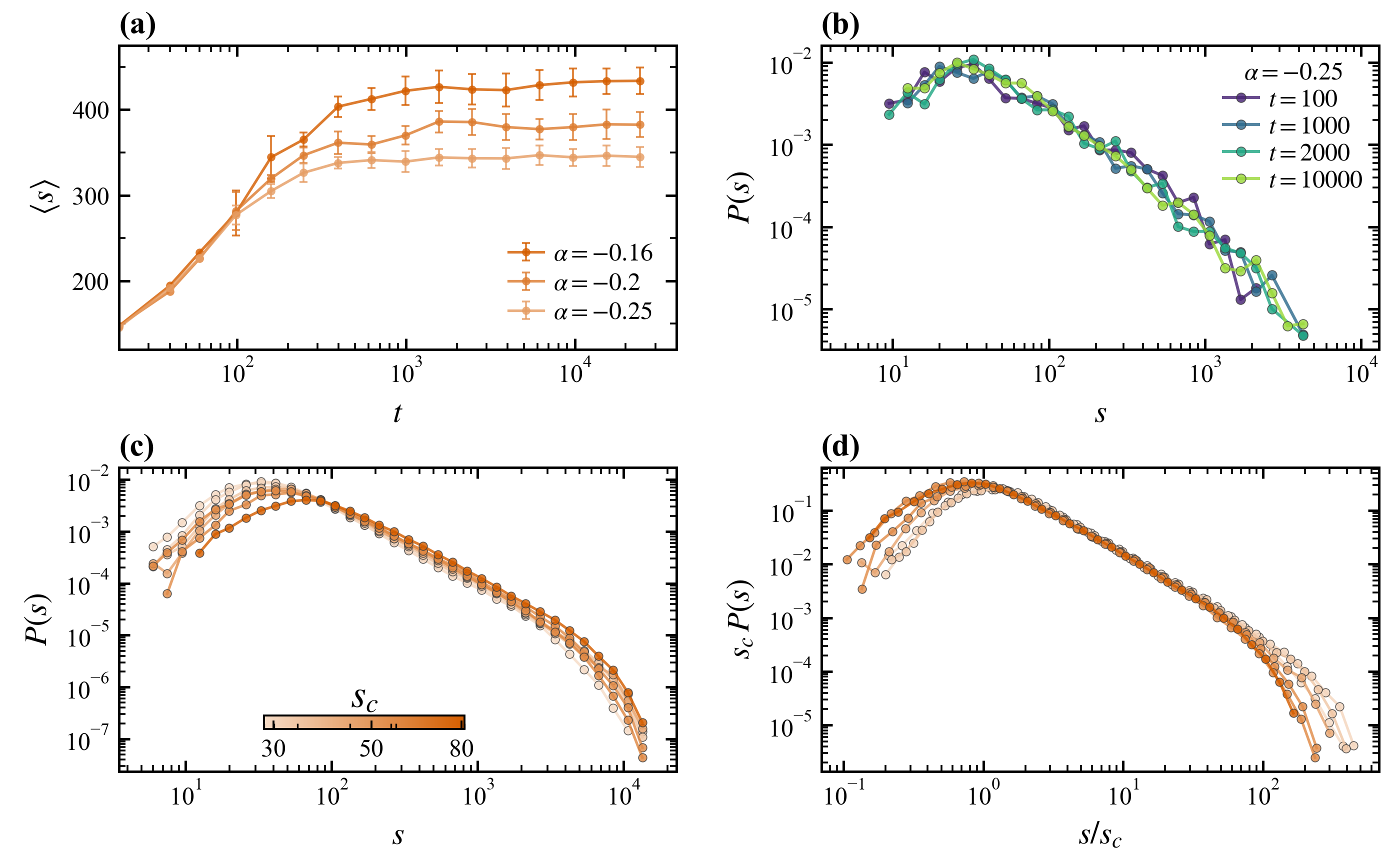}
    \caption{\textbf{Dynamic finite-cluster state and cluster-size scaling.}
    (a) Temporal evolution of the mean cluster size $\langle s\rangle$ for $\alpha=-0.16$, $-0.20$, and $-0.25$. Symbols represent averages of $\langle s\rangle$, sampled at intervals of $\Delta t=20$, over logarithmically spaced time windows. Error bars indicate the standard deviation within each window, characterizing the amplitude of temporal fluctuations.
    (b) Cluster-size distributions $P(s)$ at $t=100$, $1000$, $2000$, and $10^4$ for $\alpha=-0.25$. The remaining flow parameters in (a) and (b) are $\eta=\eta_1=\beta=1$.
    (c) Steady-state cluster-size distributions for seven different combinations of the TTSH parameters $\alpha$, $\beta$, $\eta$, and $\eta_1$, colored according to the characteristic cluster size $s_c$ given by Eq.~\eqref{eq:sc}.
    (d) Rescaled cluster-size distributions, $s_cP(s)$ versus $s/s_c$, exhibiting an approximate collapse for $s\gtrsim s_c$, with their maxima located near $s/s_c\simeq1$.}
    \label{fig:06}
\end{figure*}

While size-dependent transport governs coarsening when compact clusters remain intact, flow-induced fragmentation becomes increasingly important at larger $Ta$, eventually balancing fusion and sustaining a dynamic finite-cluster state. Here, we examine how the competition between tearing and cohesion selects a characteristic cluster size and governs the steady-state cluster-size distribution. Figure~\ref{fig:06}(a) shows the temporal evolution of the mean cluster size $\langle s\rangle=\sum_s sP(s)$ for three representative systems in the FC state ($\alpha=-0.16$, $-0.20$, and $-0.25$), where $P(s)$ denotes the cluster-size distribution. After an initial growth regime, $\langle s\rangle$ saturates at $t\simeq10^3$ and subsequently fluctuates around a finite value. The cluster-size distribution likewise becomes approximately stationary for $t\gtrsim10^3$, exhibiting a pronounced maximum at a finite cluster size [Fig.~\ref{fig:06}(b)]. Both the mean cluster size and the peak position remain largely insensitive to variations in the system size (see Fig.~S4 in the Supplemental Material~\cite{SM}), indicating that the finite cluster scale is an intrinsic property of the FC state rather than a finite-size effect. Importantly, the rapid decay of $F_s^{\mathrm{cr}}$ in this state (Sec.~\ref{sec:states}) indicates persistent local structural rearrangements. The saturation of cluster growth therefore reflects not kinetic arrest, as in the gel state, but a dynamic balance between aggregation and fragmentation.

To understand the physical origin of the selected cluster size, we return to the size-dependent tearing ratio $T(R)\sim\gamma u_{\rm rms}R^2/(D_e\Lambda)$ derived in Eq.~\eqref{eq:TR}. Whereas the tearing number $Ta$ characterizes the relative strength of tearing at the vortex scale and thereby organizes the emerging states, the size dependence of $T(R)$ provides a criterion for the breakup of individual clusters. Specifically, balancing flow-induced tearing against particle cohesion, $T(R_c)\sim1$, yields a characteristic radius
\begin{equation}
    R_c\sim\left(\frac{D_e\Lambda}{\gamma u_{\rm rms}}\right)^{1/2},
\end{equation}
above which compact clusters become increasingly susceptible to fragmentation. At sufficiently large $Ta$, this characteristic radius falls within the spatially coherent deformation range ($R_c\lesssim\Lambda$). For compact clusters in two dimensions, the force balance $F_{\mathrm{pull}}\sim F_{\mathrm{coh}}$ gives $s_c\sim\rho_{\mathrm{in}}R_c^2\sim\Sigma_y/(\gamma\dot\epsilon)$. Absorbing the fixed factor $\kappa a$ into the scaling prefactor, we define
\begin{equation}
    s_c\equiv\frac{\rho_{\mathrm{in}}D_e\Lambda}{\gamma u_{\mathrm{rms}}},
    \label{eq:sc}
\end{equation}
with the numerical prefactor set to unity.
At fixed particle cohesion and internal cluster density, Eq.~\eqref{eq:sc} predicts $s_c\propto\Lambda/u_{\rm rms}$. The characteristic cluster size thus decreases with increasing flow velocity and increases with increasing vortex size. Note that the ratio $\Lambda/u_{\rm rms}$ enters here as the inverse characteristic flow-induced strain rate, $\dot\epsilon^{-1}$, rather than as the flow memory time governing early aggregation. Physically, cluster fusion drives growth toward larger sizes, while the increasing susceptibility to tearing limits the survival of clusters substantially larger than $s_c$. Consequently, we expect $s_c$ to characterize both the peak position and the decay of the steady-state cluster-size distribution on its large-size side.

To test this prediction, we compare the steady-state cluster-size distributions obtained from seven active turbulent flows with different combinations of the TTSH parameters, while keeping the particle properties fixed ($D_e=1$, $\gamma=1$) [Fig.~\ref{fig:06}(c)]. Taking $\rho_{\rm in}=a^{-2}$, the characteristic cluster size $s_c$, calculated directly from the measured flow quantities $\Lambda$ and $u_{\rm rms}$ using Eq.~\eqref{eq:sc}, ranges from $29$ to $81$ particles across these systems. Remarkably, rescaling the distributions as $s_cP(s)$ versus $s/s_c$ brings their maxima close to $s/s_c\simeq1$ and yields an approximate collapse over the range $1\lesssim s/s_c\lesssim30$ [Fig.~\ref{fig:06}(d)]. This collapse directly tests the predicted flow-scale dependence $s_c\propto\Lambda/u_{\rm rms}$ and supports the proposed mechanical origin of the characteristic cluster size, whereas independent verification of the dependence on $D_e$ and $\gamma$, as well as on the interaction range $\kappa$ and local packing $\rho_{\rm in}$, remains for future work. Owing to the broad large-size tail of $P(s)$, the mean cluster size $\langle s\rangle$ in Fig.~\ref{fig:06}(a) substantially exceeds the characteristic scale $s_c$ (close to the most probable cluster size), indicating that $s_c$ marks the onset of significant tearing rather than a strict upper bound on surviving cluster sizes.

The deviations from scaling at $s<s_c$ are also physically informative. While the force balance identifies the characteristic size at which clusters become susceptible to tearing, it does not specify the sizes of the resulting fragments, which depend on cluster geometry and the local deformation imposed by the flow. These fragments are subsequently transported into contact with neighboring clusters and participate in further fusion events. The steady-state distribution therefore emerges from continual cluster growth and breakup, with the characteristic tearing scale governing the large-size statistics and the detailed aggregation and fragmentation processes influencing the small-size population.

Taken together, these results reveal two distinct consequences of the competition between flow-induced tearing and particle cohesion. The tearing number $Ta\propto u_{\rm rms}\Lambda$ at fixed cohesion characterizes the propensity of the flow to suppress macroscopic coarsening, whereas the characteristic size $s_c\propto\Lambda/u_{\rm rms}$ sets the structural scale once coarsening is arrested. Thus, state selection and cluster-size selection depend on different combinations of the characteristic flow velocity and vortex size. Active turbulence can therefore sustain a finite structural scale without suppressing microscopic rearrangements, providing a physical mechanism for nonequilibrium cluster-size selection in attractive particle systems.

\section{Discussion and conclusion}

Our results reveal distinct but interconnected roles of active turbulence in the aggregation of passive attractive particles. Its deforming action governs long-time state selection through the tearing number, with moderate tearing enabling macroscopic coarsening by disrupting arrested networks and stronger tearing sustaining a dynamic finite-cluster state. Its temporal persistence regulates early aggregation by providing a finite window of coherent transport and enhanced cluster fusion, giving rise to a common multistage pathway toward these distinct states. Its spatial correlations govern subsequent coarsening through the size dependence of cluster diffusivity, leading to growth laws that cannot be captured by a single effective temperature. Finally, when fragmentation balances fusion, the flow-induced strain competes with particle cohesion to select a finite characteristic cluster size and govern the steady-state cluster-size statistics. These multifaceted effects demonstrate that active turbulence controls not only the kinetics of aggregation but also the nature and characteristic scale of the emerging structures.

Our work complements previous studies of particle aggregation and phase ordering in active environments by identifying how distinct properties of active turbulence govern different aspects of collective growth. While earlier studies demonstrated activity-induced restructuring of attractive colloids and nonmonotonic effects of active driving on phase separation~\cite{Grober2023,YuanTanaka2024}, we identify a dimensionless tearing number that rationalizes state selection in terms of measurable flow properties and particle cohesion. Moreover, although the connection between cluster mobility and coarsening kinetics has been established in colloidal suspensions and active fluids~\cite{TatenoYuanTanaka2025,Laprade2026}, our results reveal how spatial averaging over vortical structures produces a steeper decrease in cluster diffusivity with size than under thermal noise, providing a quantitative explanation for smaller coarsening exponents despite normally diffusive cluster motion. Our results also extend previous studies of flow-arrested coarsening in binary fluids~\cite{Berti2005,Perlekar2014,Perlekar2017} by establishing a mechanical basis for cluster-size selection in directly cohesive particle systems. The distinctive contribution of the present work is thus to connect transient aggregation, nonthermal coarsening, and finite-cluster formation within a unified physical picture, identifying the separate roles of temporal persistence, spatially correlated transport, and mechanical tearing.

Beyond the present model, our results suggest that the collective organization of passive matter in active environments can be controlled through the spatiotemporal structure of the driving rather than its intensity alone. In particular, the distinct dependencies of $Ta$ and $s_c$ on $u_{\rm rms}$ and $\Lambda$ suggest the possibility of tuning the characteristic cluster size without changing the dynamical state or suppressing microscopic rearrangements. An important open question is how the energy spectrum and temporal correlations of an active flow determine the size dependence of cluster diffusivity, which would enable the prediction of coarsening kinetics directly from flow statistics. Extending the present aggregation framework to incorporate correlated cluster encounters and flow-induced fragmentation would further provide a basis for predicting the full steady-state cluster-size distribution. It would also be interesting to explore how these mechanisms are modified in three dimensions and when the emerging particle structures feed back on the active flow. Such studies could establish more general principles for understanding and controlling nonequilibrium self-organization in active environments.

\begin{acknowledgments}
This work is supported by the National Natural Science Foundation of China (No.~12374219), the National Key Research and Development Program of China (No.~2023YFA1407500), and the 111 Project (No.~B16029).
\end{acknowledgments}

\section*{Data Availability}
The simulation codes and data that support the findings of this article are available from the corresponding author upon reasonable request.

\nocite{Chandrasekhar1943}
\bibliography{TTSH}

\end{document}


\title{Supplemental Information for ``Multifaceted Effects of Active Turbulence on the Clustering of Attractive Particles''}

\author{Junteng Li }
\affiliation{Fujian Provincial Key Laboratory for Soft Functional Materials Research,
Research Institute for Biomimetics and Soft Matter, Department of
Physics, Xiamen University, Xiamen, Fujian 361005, China}


\author{Zhihong You}
\email{zhyou@xmu.edu.cn}
\affiliation{Fujian Provincial Key Laboratory for Soft Functional Materials Research,
Research Institute for Biomimetics and Soft Matter, Department of
Physics, Xiamen University, Xiamen, Fujian 361005, China}
\date{\today}

\maketitle

\section{Numerical implementation and simulation parameters}

The TTSH flow was simulated in a two-dimensional doubly periodic square domain of size $L_x\times L_y$, with $L_x=L_y$. To eliminate the pressure and impose incompressibility, we evolved the vorticity $\omega=\partial_x u_y-\partial_y u_x$ according to
\begin{align}
\partial_t\omega={}& -\lambda_0\boldsymbol{u}\cdot\boldsymbol{\nabla}\omega -\eta\nabla^2\omega -\eta_1\nabla^4\omega
-\alpha\omega \notag\\ &-\beta\left[ \partial_x\!\left(|\boldsymbol{u}|^2u_y\right)-  \partial_y\!\left(|\boldsymbol{u}|^2u_x\right)
\right],
\end{align}
where $\boldsymbol{u}=(u_x,u_y)$. The first derivatives, Laplacian, and biharmonic operator in the vorticity equation were evaluated using second-order isotropic central finite differences with periodic boundary conditions.

The domain was discretized on a uniform $N_x\times N_y$ grid, with $\Delta x=L_x/N_x$ and $\Delta y=L_y/N_y$. The resolution was chosen empirically according to the characteristic flow scale: $\Delta x=\Delta y=0.25$ was used to resolve smaller vortices and spatial structures, whereas $\Delta x=\Delta y=1$ was used for flows with larger characteristic scales to reduce the computational cost. No strict threshold was imposed between these choices; the domain size and grid resolution were selected separately for each scale test.

After each vorticity update, its zero Fourier mode was set to zero and the stream function was obtained by solving $-\nabla^2\psi=\omega$ in Fourier space using the NVIDIA CUFFT library. The velocity was reconstructed as $\boldsymbol{u}  = (\partial_y\psi,-\partial_x\psi)$ using fourth-order isotropic central finite differences, constraining the spatially uniform velocity mode to zero and ensuring discrete incompressibility of the grid velocity field. Nonlinear products were evaluated pointwise in real space, while the FFT was used only for the Poisson inversion; therefore, no spectral $2/3$ dealiasing was applied.

\section{Organization of the state diagrams at different attraction strengths}

\begin{figure}[!hbp]
    \centering
    \includegraphics[width=\linewidth]{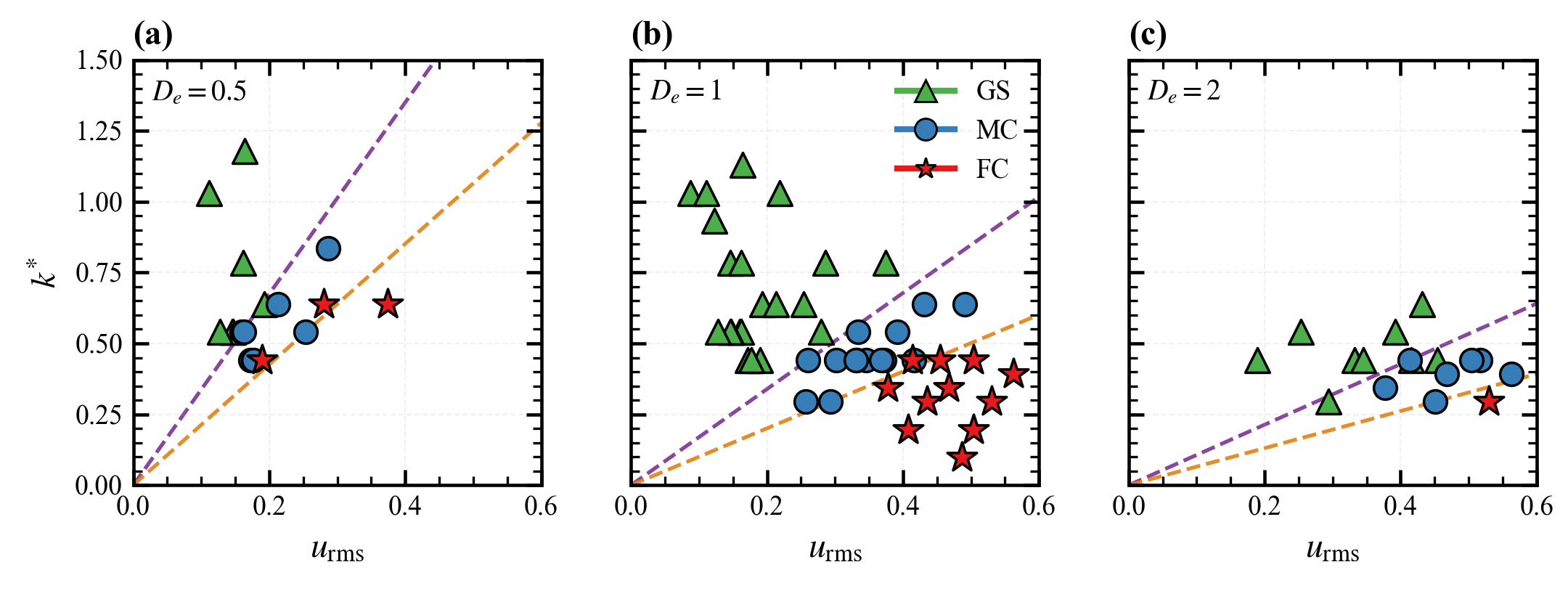}
\caption{\textbf{Effect of the Morse attraction strength on the state diagram.} State diagrams in the $(u_{\mathrm{rms}},k^{*})$ plane for (a) $D_e=0.5$, (b) $D_e=1$, and (c) $D_e=2$. Green triangles, blue circles, and red stars denote the gel state (GS), macroscopic-cluster state (MC), and finite-cluster state (FC), respectively. Purple and orange dashed lines mark the lower- and upper-$Ta$ boundaries of the macroscopic-cluster state, where $Ta=2\pi \gamma u_{\mathrm{rms}}/(k^{*}D_e)$ with $\gamma=1$.}
    \label{fig:placeholder}
\end{figure}
\FloatBarrier

\begingroup
\SItablestyle
\setlength{\tabcolsep}{5pt}

\begin{longtable}{|c|c|c|c|}
\caption{Tearing-number thresholds extracted from the limiting rays in the state diagrams using $Ta=2\pi \gamma  u_{\mathrm{rms}}/(k^{*}D_e)$ with $\gamma=1$. Limited sampling of the flow-parameter space introduces uncertainty in the estimated state boundaries.}
\label{tab:Ta-thresholds}\\
\hline

Panel
& $D_e$ & $Ta_{\mathrm{GS}\rightarrow\mathrm{MC}}$ & $Ta_{\mathrm{MC}\rightarrow\mathrm{FC}}$
\\
\hline
\endfirsthead

\multicolumn{4}{c}{\tablename~\thetable\ (continued)}\\
\hline
Panel
& $D_e$ & $Ta_{\mathrm{GS}\rightarrow\mathrm{MC}}$ & $Ta_{\mathrm{MC}\rightarrow\mathrm{FC}}$
\\
\hline
\endhead

\multicolumn{4}{r}{Continued on next page}\\
\endfoot
\endlastfoot

(a) & 0.5 & 3.724 & 5.902
\\
\hline

(b) & 1 & 3.707 & 6.270
\\
\hline

(c) & 2 & 2.943 & 4.806
\\
\hline

\end{longtable}
\endgroup

\begingroup
\SItablestyle
\setlength{\tabcolsep}{5pt}

\begin{longtable}{|ccccccc||ccccccc|}
\caption{Parameters and state classifications of the simulated systems at attraction strength $D_e = 1$. The parameter sets are arranged in ascending order of $Ta$, read from left to right and then from top to bottom.}
\label{tab:simulation_parameters_1}\\
\hline

$\lambda_0$ & $\eta$ & $\eta_{1}$ & $\alpha$ & $\beta$ & State & $Ta$ & $\lambda_0$ & $\eta$ & $\eta_{1}$ & $\alpha$ & $\beta$ & State & $Ta$
\\
\hline
\endfirsthead

\multicolumn{14}{c}{\tablename~\thetable\ (continued)}\\
\hline
$\lambda_0$ & $\eta$ & $\eta_{1}$ & $\alpha$ & $\beta$ & State & $Ta$ & $\lambda_0$ & $\eta$ & $\eta_{1}$ & $\alpha$ & $\beta$ & State & $Ta$
\\
\hline
\endhead

\multicolumn{14}{r}{Continued on next page}\\
\endfoot
\endlastfoot

3.5 & 0.06 & 0.008 & $-0.02$ & 8.0 & GS & 0.5334
&
3.5 & 0.1 & 0.008 & $-0.02$ & 8.0 & GS & 0.5621
\\ \hline

3.5 & 0.15 & 0.008 & $-0.02$ & 8.0 & GS & 0.5918
&
3.5 & 0.2 & 0.064 & $-0.02$ & 8.0 & GS & 0.6781
\\ \hline

3.5 & 0.3 & 0.125 & $-0.02$ & 8.0 & GS & 0.8267
&
3.5 & 0.4 & 0.125 & $-0.02$ & 8.0 & GS & 0.9129
\\ \hline

3.5 & 0.2 & 0.064 & $-0.02$ & 4.0 & GS & 1.1711
&
3.5 & 0.3 & 0.125 & $-0.02$ & 4.0 & GS & 1.2948
\\ \hline

3.5 & 0.4 & 0.125 & $-0.02$ & 4.0 & GS & 1.3304
&
3.5 & 0.7 & 1.0 & $-0.05$ & 8.0 & GS & 1.4867
\\ \hline

3.5 & 0.7 & 1.0 & $-0.1$ & 8.0 & GS & 1.6996
&
3.5 & 0.7 & 1.0 & $-0.15$ & 10.0 & GS & 1.7068
\\ \hline

3.5 & 0.7 & 1.0 & $-0.2$ & 10.0 & GS & 1.8624
&
3.5 & 0.7 & 1.0 & $-0.15$ & 8.0 & GS & 1.8868
\\ \hline

3.5 & 0.2 & 0.064 & $-0.02$ & 2.0 & GS & 1.8954
&
3.5 & 0.3 & 0.125 & $-0.02$ & 2.0 & GS & 2.0952
\\ \hline

3.5 & 0.4 & 0.125 & $-0.02$ & 2.0 & GS & 2.2896
&
3.5 & 0.2 & 0.008 & $-0.02$ & 1.0 & GS & 2.412
\\ \hline

3.5 & 0.7 & 1.0 & $-0.25$ & 10.0 & GS & 2.4486
&
3.5 & 0.2 & 0.064 & $-0.02$ & 1.0 & GS & 2.4956
\\ \hline

3.5 & 0.7 & 1.0 & $-0.2$ & 8.0 & GS & 2.5119
&
3.5 & 0.7 & 1.0 & $-0.25$ & 8.0 & GS & 2.6953
\\ \hline

3.5 & 0.4 & 0.125 & $-0.02$ & 1.0 & GS & 2.9999
&
3.5 & 0.3 & 0.125 & $-0.02$ & 1.0 & GS & 3.2554
\\ \hline

3.5 & 0.7 & 1.0 & $-0.01$ & 1.0 & MC & 3.7072
&
3.5 & 0.2 & 0.064 & $-0.02$ & 0.5 & MC & 3.8908
\\ \hline

3.5 & 0.4 & 0.125 & $-0.1$ & 1.0 & MC & 4.2473
&
3.5 & 0.8 & 1.0 & $-0.01$ & 1.0 & MC & 4.2993
\\ \hline

3.5 & 1.0 & 1.0 & $-0.01$ & 1.0 & MC & 4.555
&
3.5 & 0.2 & 0.064 & $-0.1$ & 1.0 & MC & 4.71
\\ \hline

3.5 & 0.8 & 1.0 & $-0.04$ & 1.0 & MC & 4.7223
&
3.5 & 0.4 & 0.125 & $-0.02$ & 0.5 & MC & 4.834
\\ \hline

3.5 & 0.9 & 1.0 & $-0.01$ & 1.0 & MC & 4.9201
&
3.5 & 0.3 & 0.125 & $-0.02$ & 0.5 & MC & 5.2381
\\ \hline

3.5 & 0.9 & 1.0 & $-0.04$ & 1.0 & MC & 5.2964
&
3.5 & 0.7 & 1.0 & $-0.25$ & 4.0 & MC & 5.4764
\\ \hline

3.5 & 0.9 & 1.0 & $-0.09$ & 1.0 & FC & 5.8861
&
3.5 & 1.0 & 1.0 & $-0.04$ & 1.0 & MC & 5.9118
\\ \hline

3.5 & 0.7 & 1.0 & $-0.04$ & 1.0 & MC & 6.2702
&
3.5 & 1.0 & 1.0 & $-0.09$ & 1.0 & FC & 6.4585
\\ \hline

3.5 & 0.8 & 1.0 & $-0.09$ & 1.0 & FC & 6.9040
&
3.5 & 1.0 & 1.0 & $-0.16$ & 1.0 & FC & 7.1624
\\ \hline

3.5 & 0.9 & 1.0 & $-0.16$ & 1.0 & FC & 8.5436
&
3.5 & 1.0 & 1.0 & $-0.25$ & 1.0 & FC & 8.9919
\\ \hline

3.5 & 0.8 & 1.0 & $-0.16$ & 1.0 & FC & 9.2823
&
3.5 & 0.9 & 1.0 & $-0.25$ & 1.0 & FC & 11.3042
\\ \hline

3.5 & 0.7 & 1.0 & $-0.16$ & 1.0 & FC & 13.0363
&
3.5 & 0.8 & 1.0 & $-0.25$ & 1.0 & FC & 16.1099
\\ \hline

3.5 & 0.7 & 1.0 & $-0.25$ & 1.0 & FC & 31.1272
&
& & & & & &
\\ \hline

\end{longtable}
\endgroup

\begingroup
\SItablestyle
\setlength{\tabcolsep}{5pt}

\begin{longtable}{|ccccccc||ccccccc|}
\caption{Parameters and state classifications of the simulated systems at attraction strength $D_e = 0.5$. The parameter sets are arranged in ascending order of $Ta$, read from left to right and then from top to bottom.}
\label{tab:simulation_parameters_2}\\
\hline

$\lambda_0$ & $\eta$ & $\eta_{1}$ & $\alpha$ & $\beta$ & State & $Ta$ & $\lambda_0$ & $\eta$ & $\eta_{1}$ & $\alpha$ & $\beta$ &
State & $Ta$
\\
\hline
\endfirsthead

\multicolumn{14}{c}{\tablename~\thetable\ (continued)}\\
\hline
$\lambda_0$ & $\eta$ & $\eta_{1}$ & $\alpha$ & $\beta$ & State & $Ta$ & $\lambda_0$ & $\eta$ & $\eta_{1}$ & $\alpha$ & $\beta$ & State & $Ta$
\\
\hline
\endhead

\multicolumn{14}{r}{Continued on next page}\\
\endfoot
\endlastfoot

3.5 & 0.2 & 0.064 & $-0.02$ & 8.0 & GS & 1.3575
&
3.5 & 0.4 & 0.125 & $-0.02$ & 8.0 & GS & 1.7490
\\ \hline

3.5 & 0.3 & 0.125 & $-0.02$ & 4.0 & GS & 2.5896
&
3.5 & 0.7 & 1.0 & $-0.05$ & 8.0 & GS & 2.9768
\\ \hline

3.5 & 0.7 & 1.0 & $-0.10$ & 8.0 & GS & 3.4003
&
3.5 & 0.7 & 1.0 & $-0.15$ & 10.0 & GS & 3.4103
\\ \hline

3.5 & 0.7 & 1.0 & $-0.20$ & 10.0 & MC & 3.7244
&
3.5 & 0.7 & 1.0 & $-0.15$ & 8.0 & MC & 3.7762
\\ \hline

3.5 & 0.2 & 0.064 & $-0.02$ & 2.0 & GS & 3.7966
&
3.5 & 0.3 & 0.125 & $-0.02$ & 2.0 & MC & 4.1962
\\ \hline

3.5 & 0.4 & 0.125 & $-0.02$ & 2.0 & MC & 4.3141
&
3.5 & 0.2 & 0.008 & $-0.02$ & 1.0 & GS & 4.8254
\\ \hline

3.5 & 0.7 & 1.0 & $-0.25$ & 10.0 & MC & 4.9009
&
3.5 & 0.7 & 1.0 & $-0.20$ & 8.0 & MC & 5.0280
\\ \hline

3.5 & 0.7 & 1.0 & $-0.25$ & 8.0 & FC & 5.3949
&
3.5 & 0.3 & 0.125 & $-0.02$ & 1.0 & FC & 5.5135
\\ \hline

3.5 & 0.2 & 0.064 & $-0.02$ & 1.0 & MC & 5.9020
&
3.5 & 0.4 & 0.125 & $-0.02$ & 1.0 & FC & 7.3730
\\ \hline

\end{longtable}
\endgroup

\begingroup
\SItablestyle
\setlength{\tabcolsep}{5pt}

\begin{longtable}{|ccccccc||ccccccc|}
\caption{Parameters and state classifications of the simulated systems at attraction strength $D_e = 2$. The parameter sets are arranged in ascending order of $Ta$, read from left to right and then from top to bottom.}
\label{tab:simulation_parameters_3}\\
\hline

$\lambda_0$ & $\eta$ & $\eta_{1}$ & $\alpha$ & $\beta$ & State & $Ta$ & $\lambda_0$ & $\eta$ & $\eta_{1}$ & $\alpha$ & $\beta$ &
State & $Ta$
\\
\hline
\endfirsthead

\multicolumn{14}{c}{\tablename~\thetable\ (continued)}\\
\hline
$\lambda_0$ & $\eta$ & $\eta_{1}$ & $\alpha$ & $\beta$ & State & $Ta$ & $\lambda_0$ & $\eta$ & $\eta_{1}$ & $\alpha$ & $\beta$ & State & $Ta$
\\
\hline
\endhead

\multicolumn{14}{r}{Continued on next page}\\
\endfoot
\endlastfoot

3.5 & 0.7 & 1.0 & $-0.25$ & 8.0 & GS & 1.3485
&
3.5 & 0.2 & 0.064 & $-0.02$ & 1.0 & GS & 1.4755
\\ \hline

3.5 & 0.4 & 0.125 & $-0.10$ & 1.0 & GS & 2.1218
&
3.5 & 1.0 & 1.0 & $-0.01$ & 1.0 & GS & 2.2790
\\ \hline

3.5 & 0.8 & 1.0 & $-0.04$ & 1.0 & GS & 2.3597
&
3.5 & 0.9 & 1.0 & $-0.01$ & 1.0 & GS & 2.4566
\\ \hline

3.5 & 0.9 & 1.0 & $-0.09$ & 1.0 & MC & 2.9426
&
3.5 & 1.0 & 1.0 & $-0.04$ & 1.0 & GS & 2.9556
\\ \hline

3.5 & 0.7 & 1.0 & $-0.04$ & 1.0 & GS & 3.1293
&
3.5 & 1.0 & 1.0 & $-0.09$ & 1.0 & GS & 3.2306
\\ \hline

3.5 & 0.8 & 1.0 & $-0.09$ & 1.0 & MC & 3.4495
&
3.5 & 1.0 & 1.0 & $-0.16$ & 1.0 & MC & 3.5819
\\ \hline

3.5 & 1.0 & 1.0 & $-0.18$ & 1.0 & MC & 3.6781
&
3.5 & 0.9 & 1.0 & $-0.16$ & 1.0 & MC & 3.7432
\\ \hline

3.5 & 1.0 & 1.0 & $-0.25$ & 1.0 & MC & 4.5046
&
3.5 & 0.8 & 1.0 & $-0.18$ & 1.0 & MC & 4.8057
\\ \hline

3.5 & 0.9 & 1.0 & $-0.25$ & 1.0 & FC & 5.6549
&
& & & & & &
\\ \hline

\end{longtable}
\endgroup

\section{Dynamic scaling of late-stage coarsening}

\begin{figure}[!htbp]
    \centering    
    \includegraphics[width=\linewidth]{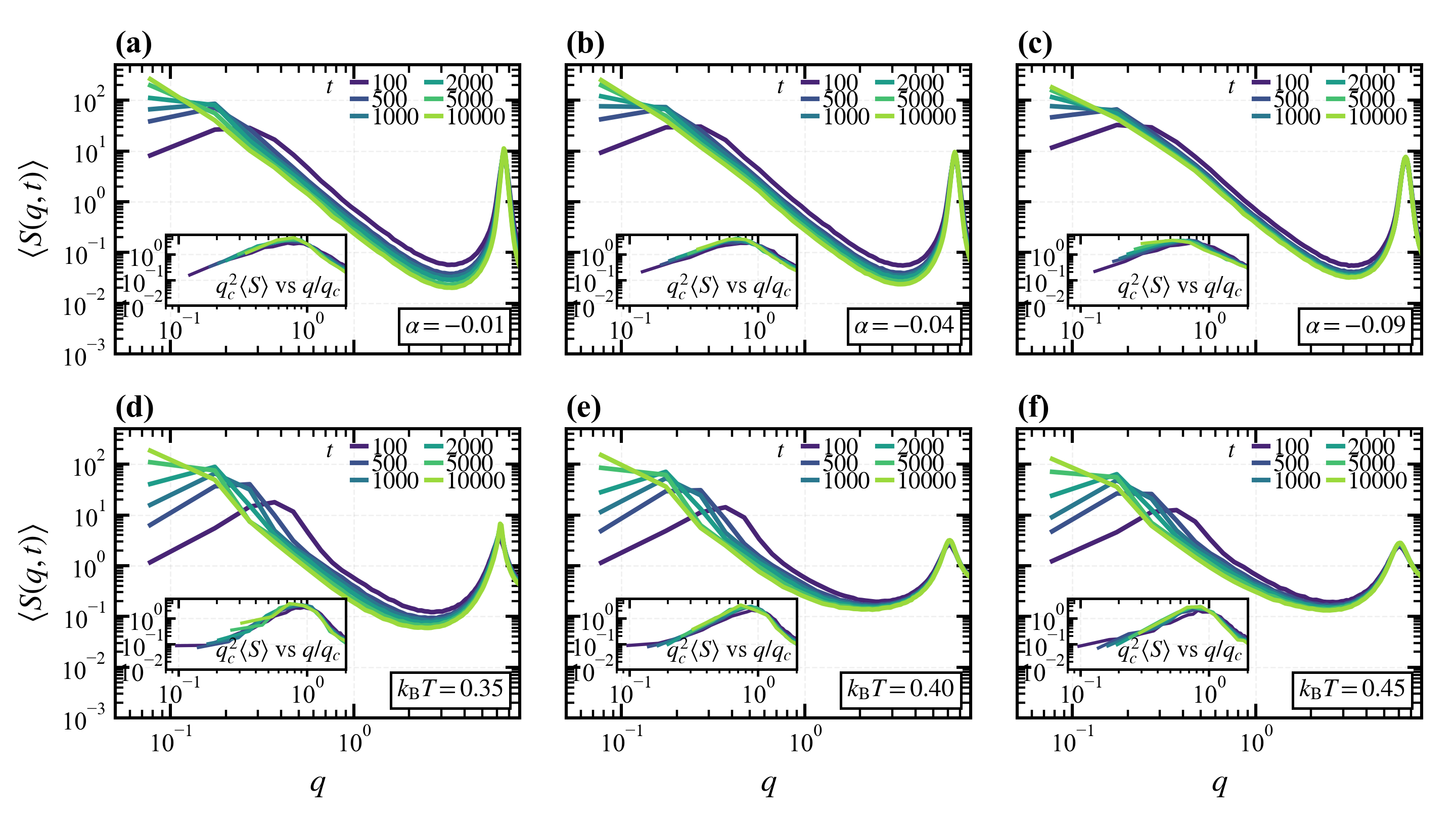}
\caption{\textbf{Dynamic scaling of the structure factor.}
(a)--(c) Radially averaged structure factors $\langle S(q,t)\rangle$ at successive times for active turbulence with $\alpha=-0.01$, $-0.04$, and $-0.09$, and (d)--(f) for thermal noise with $k_BT=0.35$, $0.40$, and $0.45$, respectively. The insets show $q_c^2\langle S(q,t)\rangle$ versus $q/q_c$, with $q_c=2\pi/L(t)$; the collapse obtained for all six conditions confirms self-similar coarsening governed by a single growing length scale.}
\label{fig:04}
\end{figure}
Figure~\ref{fig:04} provides the dynamic-scaling tests for the six driving conditions presented in Fig.~4 of the main text.

\section{Scaling theory for diffusion-limited cluster coalescence}

We consider the late coarsening regime, in which the initial local aggregation has ended and the clusters grow only through the diffusion and irreversible coalescence of pre-existing clusters. In this regime the clusters are compact, the center of mass of each cluster performs a random walk, and two clusters coalesce once their boundaries come into contact. Under active turbulence, the center of mass performs a random walk only on times longer than the correlation time of the flow.

\subsection{Population balance}

Let $c_s(t)$ denote the number density of clusters containing $s$ particles, and let $K_{ij}$ denote the collision kernel, defined such that $K_{ij}c_ic_j$ is the number of coalescence events between $i$- and $j$-clusters per unit area and unit time for $i\neq j$, and $\frac{1}{2}K_{ii}c_i^2$ for $i=j$. Binary irreversible coalescence is described by the Smoluchowski coagulation equation~\cite{Smoluchowski1918,TatenoYuanTanaka2025}
\begin{equation}
\frac{\mathrm d c_s}{\mathrm d t}
=\frac{1}{2}\sum_{i+j=s}K_{ij}c_ic_j
-c_s\sum_{j}K_{sj}c_j ,
\label{eq:smoluchowski}
\end{equation}
in which the first term counts the formation of $s$-clusters from smaller ones, with the factor $1/2$ removing double counting, and the second term counts the loss of $s$-clusters by coalescence. Summing Eq.~\eqref{eq:smoluchowski} over $s$ gives the evolution of the total cluster number density $\rho_{\mathrm c}=\sum_s c_s$,
\begin{equation}
\frac{\mathrm d\rho_{\mathrm c}}{\mathrm d t}
=-\frac{1}{2}\sum_{i,j}K_{ij}c_ic_j ,
\label{eq:rhoc_rate}
\end{equation}
because every coalescence event removes one cluster, whereas the total number of particles $\sum_s s\,c_s$ is conserved. Since a compact cluster of radius $R$ contains $s\propto R^2$ particles, particle conservation gives
\begin{equation}
\rho_{\mathrm c}=A\,R^{-2},
\qquad
\ell=\rho_{\mathrm c}^{-1/2}\propto R ,
\label{eq:cluster_density}
\end{equation}
where $R$ is the typical cluster radius, $\ell$ is the typical intercluster spacing, and $A=\rho_{\mathrm c}R^2=\phi_{\mathrm{cl}}/\pi$ is a constant set by the area fraction $\phi_{\mathrm{cl}}$ covered by clusters. Equation~\eqref{eq:smoluchowski} is a mean-field description: the encounter rate is taken to be proportional to the product of the mean densities, and evaporation and fragmentation are neglected.

\subsection{Pair correlation around a test cluster}

The collision kernel follows from a two-body problem. We consider the relative motion in a frame centered on an $i$-cluster and denote by $c(r,t)$ the number density of $j$-cluster centers at distance $r$ from it. Neglecting correlations between the long-time displacements of neighboring clusters, we approximate their relative diffusivity by $D_i+D_j$, where $D_i$ and $D_j$ are their respective long-time center-of-mass diffusion coefficients. Coalescence occurs when the center-to-center distance reaches the contact distance $R_{ij}=R_i+R_j$, where $R_i$ is the radius of an $i$-cluster.

Besides diffusion, the density $c$ changes through two coalescence processes. Coalescence with the test cluster occurs at contact and is described by the absorbing boundary at $r=R_{ij}$. Coalescence with other clusters occurs throughout $r>R_{ij}$ and is described by the rate $\Gamma(t)$, the number of coalescence events per $j$-cluster per unit time. This process reduces the local density at the rate $\Gamma c$ and, far from the test cluster, the bulk density at the rate $\Gamma c_\infty$. We take $\Gamma$ to be independent of $r$, which neglects the depletion of the other clusters near the test cluster , and we neglect the production of $j$-clusters from smaller clusters in this local loss-only description. Hence
\begin{equation}
\partial_t c=(D_i+D_j)\nabla^2 c-\Gamma c,
\qquad
\frac{\mathrm d c_\infty}{\mathrm d t}=-\Gamma c_\infty ,
\label{eq:pair_density}
\end{equation}
where $c_\infty(t)=c_j(t)$ is the bulk density of $j$-clusters. The pair correlation function $g(r,t)=c(r,t)/c_\infty(t)$ removes the uniform loss and satisfies
\begin{equation}
\partial_t g=(D_i+D_j)\nabla^2 g,
\qquad
g(R_{ij},t)=0,
\qquad
g(r,0)=1,
\qquad
g(r\to\infty,t)=1 .
\label{eq:g_equation}
\end{equation}
Here $g$ is the partner density relative to that of an uncorrelated arrangement. The initial condition $g(r,0)=1$ assumes that the clusters are uncorrelated at the onset of the coalescence regime, from which $t$ is measured. The region where $g<1$ is the depletion zone, from which the test cluster has already absorbed its partners.

\subsection{Collision kernel and coarsening law}

Each $i$-cluster absorbs $j$-clusters at the rate $K_{ij}c_\infty$, which equals the diffusive flux of $j$-clusters through the contact surface. The depletion zone extends from $r=R_{ij}$ to an outer radius $R_{\mathrm{out}}$, beyond which $g\simeq1$. Inside the zone, a partner diffuses over a distance $r$ within the time $r^2/(D_i+D_j)$, which for $r\ll R_{\mathrm{out}}$ is much shorter than the time $t\sim R_{\mathrm{out}}^2/(D_i+D_j)$ over which the cluster radius, the diffusivity, and $c_\infty$ change. The profile therefore follows the slow growth of the clusters in a quasistatic state, $\nabla^2g\simeq0$ (equivalently $\nabla^2c\simeq0$ at fixed $c_\infty$), and partners stream toward the test cluster without accumulating between two concentric circles. The same flux $K_{ij}c_\infty=\Sigma(r)(D_i+D_j)\,\partial_r c$ thus crosses every circle with $R_{ij}<r<R_{\mathrm{out}}$, and substituting $c=c_\infty g$ gives
\begin{equation}
\Sigma(r)\,(D_i+D_j)\,\frac{\mathrm d g}{\mathrm d r}=K_{ij},
\label{eq:kernel_flux}
\end{equation}
where $\Sigma(r)$ denotes the circumference $2\pi r$ in two dimensions and the surface area $4\pi r^2$ in three dimensions. Integrating from $g(R_{ij})=0$ to $g(R_{\mathrm{out}})=1$ gives
\begin{equation}
K_{ij}=\frac{D_i+D_j}{\displaystyle\int_{R_{ij}}^{R_{\mathrm{out}}}\frac{\mathrm d r}{\Sigma(r)}},
\label{eq:kernel_conductance}
\end{equation}
so that the kernel is the diffusive conductance between the contact surface and the edge of the depletion zone.

During coarsening the cluster radius and the intercluster spacing both scale with the characteristic length, so that $R_{\mathrm{out}}\propto\ell$ and $R_{\mathrm{out}}/R_{ij}$ is constant. In three dimensions Eq.~\eqref{eq:kernel_conductance} then gives $K_{ij}^{\mathrm{3D}}=4\pi R_{ij}(D_i+D_j)/(1-R_{ij}/R_{\mathrm{out}})\propto 4\pi R_{ij}(D_i+D_j)$, which has the same scaling as the Smoluchowski kernel $4\pi(R_i+R_j)(D_i+D_j)$~\cite{Smoluchowski1918,Chandrasekhar1943} used in Ref.~\cite{TatenoYuanTanaka2025}. In two dimensions it gives
\begin{equation}
K_{ij}^{\mathrm{2D}}=\frac{2\pi(D_i+D_j)}{\ln(R_{\mathrm{out}}/R_{ij})} .
\label{eq:kernel_Rout}
\end{equation}

For clusters of comparable size, $R_i\sim R_j\sim R$, we set $D_i+D_j=2D(R)$ and $R_{ij}=2R$, with $D(R)=BR^{-p}$ from the rigid-disk measurements. Writing $R_{\mathrm{out}}=C\ell$ (with constant $C$ ensuring $R_{\mathrm{out}}>2R$), Eq.~\eqref{eq:kernel_Rout} gives
\begin{equation}
K^{\mathrm{2D}}(R)\sim\frac{4\pi D(R)}{\ln(C\ell/2R)}
\propto R^{-p}.
\label{eq:collision_kernel}
\end{equation}
The value of $C=R_{\mathrm{out}}/\ell$ affects the prefactor but not the scaling exponent.

Within this scaling description, the comparable-size approximation reduces Eq.~\eqref{eq:rhoc_rate} to $\mathrm{d}\rho_{\mathrm c}/\mathrm{d}t\simeq-K^{\mathrm{2D}}(R)\rho_{\mathrm c}^2/2$. Using $\rho_{\mathrm c}=AR^{-2}$, we obtain
\begin{equation}
\frac{\mathrm{d}R}{\mathrm{d}t} \simeq\frac{AK^{\mathrm{2D}}(R)}{4R} \propto R^{-(p+1)}.
\end{equation}
Integrating yields
\begin{equation}
R(t)\propto t^{1/(p+2)},
\qquad \nu=\frac{1}{p+2}.
\label{eq:coarsening_law}
\end{equation}

Physically, cluster coalescence increases both the cluster radius and the distance to neighboring clusters, while the diffusivity decreases as $R^{-p}$. Consequently, the collision time grows as $R^{p+2}$, progressively slowing the coarsening. The measured length $L(t)\propto R(t)$ therefore follows the same growth law. Table~\ref{tab:transport-exponents} summarizes the independently measured transport exponents $p$, the resulting predictions $\nu_{\mathrm{predict}}=1/(p+2)$ from Eq.~\eqref{eq:coarsening_law}, and the coarsening exponents $\nu_{\mathrm{measure}}$ measured from simulations.

\begin{longtable}{|c|c|c|c|c|}
\caption{Predicted and measured coarsening exponents.
The transport exponent $p$ is obtained independently from the rigid-disk measurements of $D(R)\sim R^{-p}$ in the main text, and $\nu_{\mathrm{predict}}=1/(p+2)$. The measured exponent $\nu_{\mathrm{measure}}$ is obtained from a linear fit of $\ln L$ versus $\ln t$ in the self-similar regime for $L_x=L_y=256$.}
\label{tab:transport-exponents}\\
\hline
Driving & Parameter & $p$ & $\nu_{\mathrm{predict}}$ & $\nu_{\mathrm{measure}}$ \\
\hline
\endfirsthead

\multicolumn{5}{c}{\tablename~\thetable\ (continued)}\\
\hline
Driving & Parameter & $p$ & $\nu_{\mathrm{predict}}$ & $\nu_{\mathrm{measure}}$ \\
\hline
\endhead

\multicolumn{5}{r}{Continued on next page}\\
\endfoot
\endlastfoot

Active turbulence & $\alpha=-0.01$ & 2.90 & 0.20 & 0.21 \\ \hline
Active turbulence & $\alpha=-0.04$ & 2.75 & 0.21 & 0.22 \\ \hline
Active turbulence & $\alpha=-0.09$ & 2.57 & 0.22 & 0.18 \\ \hline
Thermal noise & $k_BT=0.30$  & 2.0 & 0.25 & 0.20  \\ \hline
Thermal noise & $k_BT=0.35$ & 2.0 & 0.25 & 0.27 \\ \hline
Thermal noise & $k_BT=0.40$ & 2.0 & 0.25 & 0.27 \\ \hline
Thermal noise & $k_BT=0.45$ & 2.0 & 0.25 & 0.26 \\ \hline
Thermal noise & $k_BT=0.50$  & 2.0 & 0.25 & 0.22 \\ \hline

\end{longtable}

\section{Finite-size effects}

We varied the square system size at fixed particle number density to examine finite-size effects on late-stage coarsening. Under active turbulence, the fitted coarsening exponents exhibit a noticeable system-size dependence [Figs.~S3(a)--S3(c)], possibly reflecting the additional characteristic length scale $\Lambda$ introduced by the flow, as enlarging the domain at fixed density increases the number of vortices $L_{\rm box}/\Lambda$ across the system. Under thermal noise, by contrast, the coarsening exponents exhibit only weak system-size dependence over the investigated range [Figs.~S3(d)--S3(f)]. Across all three system sizes, the active coarsening exponents remain systematically smaller than their thermal counterparts.

\begin{figure}[!htb]
    \centering
    \includegraphics[width=\linewidth,height=0.42\textheight,keepaspectratio]{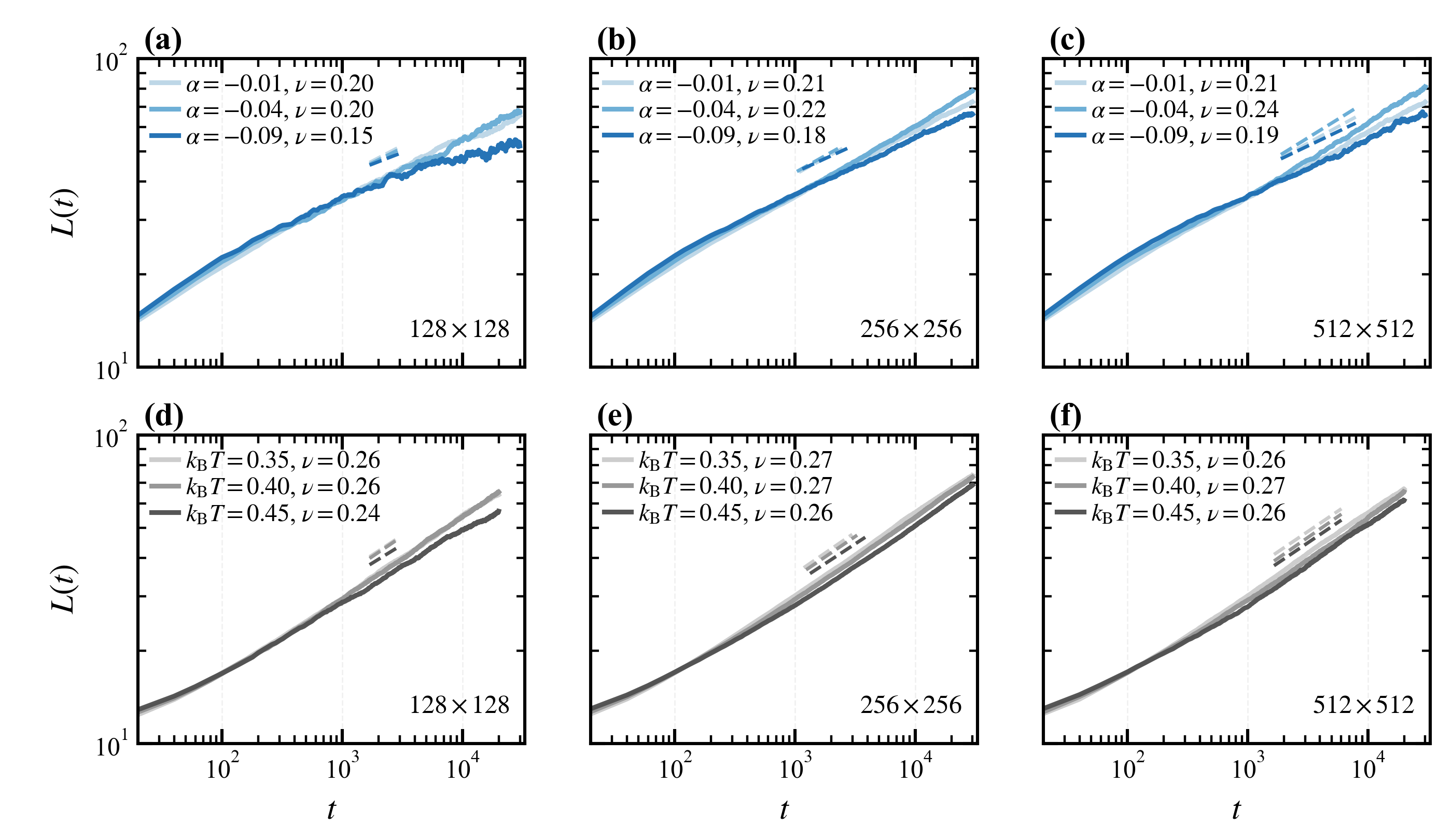}
    \caption{\textbf{Finite-size test of late-stage coarsening.}
    Characteristic length $L(t)$ for system sizes $L_x=L_y=128$, $256$, and $512$ under (a)--(c) active turbulence and (d)--(f) thermal noise. Dashed lines indicate fitted slopes (shifted vertically for clarity), obtained over $1000\le t\le 5000$ for $L_x=L_y=128$ and using the criterion of Fig.~4 for $L_x=L_y=256$ and $512$; fitted exponents are listed in each panel.}
    \label{fig:05}
\end{figure}

For the finite-cluster state (FC), enlarging the system extends the tail of $P(s)$ to larger $s$, whereas the mean cluster size $\langle s\rangle$ and the peak of $P(s)$ hardly change [Fig.~S4]. The finite cluster scale of the FC state is therefore not a finite-size effect.

\begin{figure}[!htb]
    \centering
    \includegraphics[width=\linewidth,height=0.42\textheight,keepaspectratio]{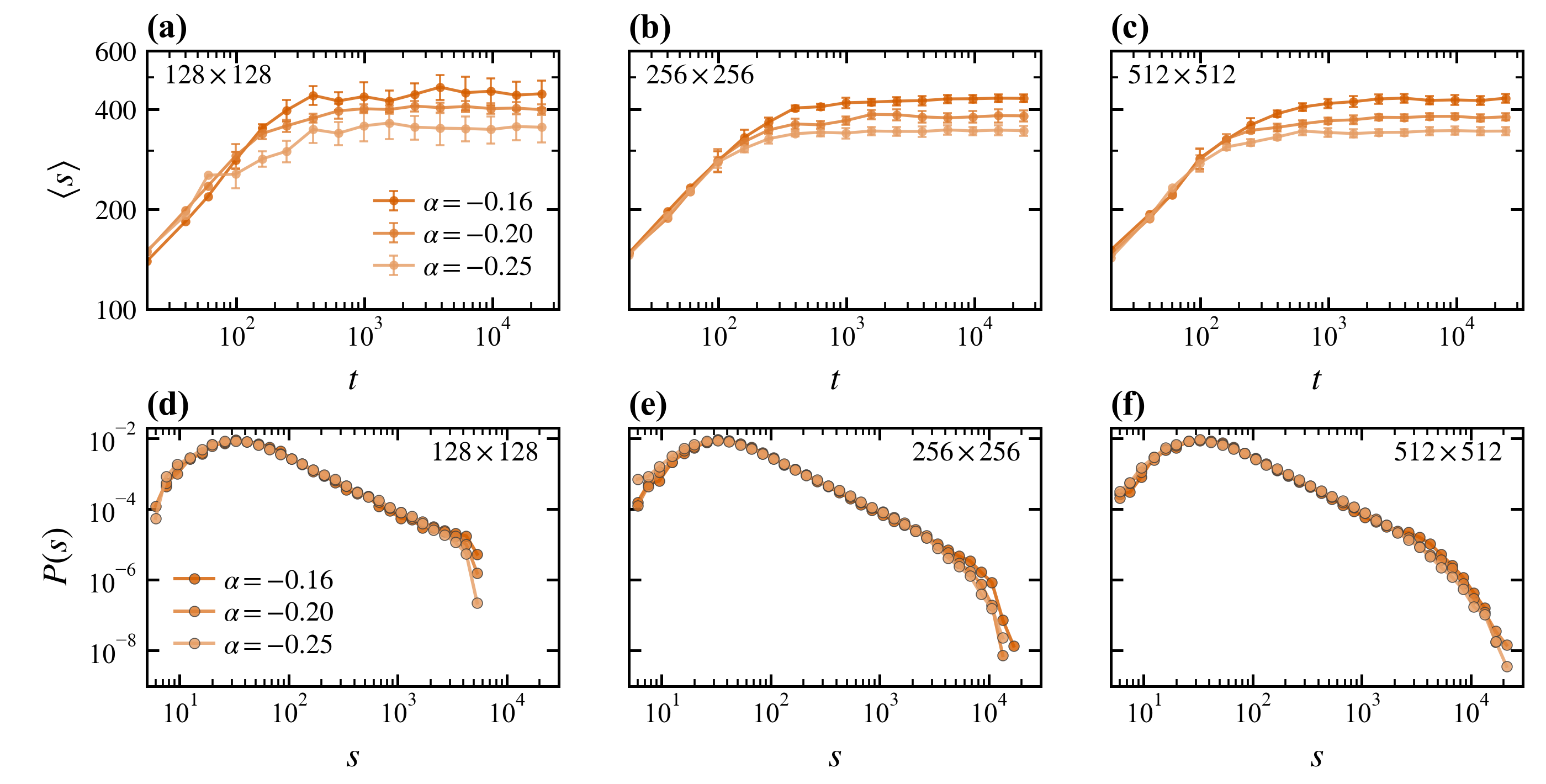}
    \caption{\textbf{Finite-size test of the finite-cluster state.}
    (a)--(c) Mean cluster size $\langle s \rangle$ and (d)--(f) steady-state cluster-size distribution $P(s)$ for $L_x=L_y=128$, $256$, and $512$, respectively. Results are shown for $\alpha=-0.16$, $-0.20$, and $-0.25$ with $\eta=\eta_1=\beta=1$.}
    \label{fig:S4}
\end{figure}

\FloatBarrier
\bibliography{TTSH}
\bibliographystyle{unsrt}